\documentclass[a4paper,11pt]{article}
\usepackage{jheppub} % for details on the use of the package, please see the JINST-author-manual
\usepackage{graphics}
\usepackage{lineno}
\usepackage{mathtools}
\usepackage{hyperref}
\usepackage{stmaryrd}
\usepackage{tikz-cd}
\usepackage{subcaption}
\usepackage{amsmath}
\usepackage{amsthm}
\usepackage{enumitem}
\usepackage{bbm}
\usepackage{mathrsfs}
\usetikzlibrary{arrows.meta,positioning,calc}
\def\P{{\mathsf P}}
\def\X{{\mathsf X}}
\def\ZZ{{\mathsf Z}}
\def\q{{\mathsf q}}
\def\t{{\mathsf t}}
\def\u{{\mathsf u}}

\newcommand{\moddual}[1]{\prescript{\vee}{}{#1}}

\preprint{ZMP-HH/26-40}

\title{\boldmath Scattering in the hyperbolic spin Ruijsenaars--Schneider model and affine Toda solitons}

\author[a]{Gleb Arutyunov,}
\author[b,c]{Hrachya Babujian}
\author[a]{and Lukas Hardi}
\affiliation[a]{II. Institut für Theoretische Physik, Universität Hamburg, \\ Luruper Chaussee 149, 22761 Hamburg, Germany}
\affiliation[b]{Yerevan Physics Institute, \\
2 Alikhanyan Brothers Str., Yerevan, 0036, Armenia}
\affiliation[c]{Beijing Institute of Mathematical Sciences and Applications (BIMSA), \\
No. 544, Hefangkou Village, Huaibei Town, Huairou District, Beijing, 101408, China}

\emailAdd{gleb.arutyunov@desy.de}
\emailAdd{babujian@yerphi.am}
\emailAdd{lukas.hardi@desy.de}

\begin{abstract}{
We study two-particle scattering in the quantum hyperbolic spin Ruijsenaars--Schneider model and its relation to affine Toda solitons. Starting from the generalized Macdonald operator Hamiltonians of \cite{arutyunovQuantumTrigonometricSpin2026}, we construct, at coupling $t = q^{-1}$, a reduced state space of spin-valued wavefunctions. In the two-particle sector, we compare the resulting Hamiltonians with the spin Macdonald operators of Cherednik and Lamers--Pasquier--Serban using the factorizing twist of Maillet and Sanchez de Santos. We also construct commuting modular-dual Hamiltonians on an analytic extension of the reduced space. We then consider the scattering problem for independent parameters $t$ and $q$ of unit modulus, and find that the scattering problem separates into two sectors governed by the spinless Ruijsenaars--Schneider model at effective couplings $t$ and $qt$, respectively. Their amplitudes give the two-particle $S$-matrix $S(u)=S^0_{t,q}(u)\check R(u)$, where $S^0_{t,q}(u)$ is the spinless hyperbolic scattering phase at coupling $t$ and $\check R(u)$ is the braided trigonometric $R$-matrix acting on the two spin spaces. Although the modular-dual Hamiltonian acts trivially on spin variables, joint physical scattering eigenfunctions carry the same matrix scattering amplitudes. On a specified logarithmic lift of the locus $t^\ell=q$, this $S$-matrix agrees with the fundamental soliton $S$-matrix of $A_{\ell-1}^{(1)}$ affine Toda field theory, and the physically normalized modular-dual Hamiltonian reproduces the correct two-soliton dispersion relation.  
Assuming factorized scattering, we construct $S$-matrices for candidate bound states of the hyperbolic spin Ruijsenaars--Schneider model by fusion and recover the $S$-matrices of higher soliton species in affine Toda field theory. 
}
\end{abstract}

\newtheorem{theorem}{Theorem}[section]
\newtheorem{lemma}[theorem]{Lemma}

\theoremstyle{definition}

\theoremstyle{remark}

\theoremstyle{remark}

\newcommand{\N}{\mathbb{N}}
\newcommand{\Z}{\mathbb{Z}}

\newcommand{\C}{\mathbb{C}}

\newcommand{\I}{\mathrm{i}}

\begin{document}
\maketitle
\flushbottom

\section{Introduction}
The Ruijsenaars--Schneider model of $N$ particles was introduced as an integrable deformation of the Calogero--Moser--Sutherland system \cite{ruijsenaarsNewClassIntegrable1986}. Its integrable extension by spin degrees of freedom with $\ell$ possible polarizations was developed by Krichever and Zabrodin in connection with elliptic solutions of the non-abelian two-dimensional Toda chain \cite{kricheverSpinGeneralizationRuijsenaarsSchneider1995}. They formulated the equations of motion and a Lax representation for the spin model, constructed their solution algebro-geometrically, and showed how its finite-dimensional dynamics arises from special elliptic solutions of the non-abelian two-dimensional Toda chain. The rational, trigonometric, and hyperbolic spin Ruijsenaars--Schneider models are degenerations of this elliptic model. The connection with the two-dimensional Toda chain makes it natural to ask whether the relationship extends beyond these special solutions to other models of Toda type.

A second such connection concerns solitons of affine Toda field theory. Braden and Hone related its classical soliton dynamics to a reduced hyperbolic spin Ruijsenaars--Schneider model, extending the correspondence between sine-Gordon solitons and the hyperbolic spinless Ruijsenaars--Schneider model \cite{bradenAffineTodaSolitons1996}. This result concerns soliton dynamics, whereas the Krichever--Zabrodin construction concerns special elliptic solutions of the non-abelian two-dimensional Toda chain. These results motivate the study of scattering in the quantum hyperbolic spin Ruijsenaars--Schneider model and its relation to scattering in quantum affine Toda field theory. Such a relation at the quantum level requires an identification of asymptotic states and cannot be inferred from the classical correspondence alone.

To pursue this comparison at the quantum level, one first needs a Hamiltonian formulation of the spin Ruijsenaars--Schneider model. The Poisson brackets of the particle positions and spin variables, together with the commuting Hamiltonians, provide the classical algebraic structure to be quantized. In the rational case, Hamiltonian reduction yielded the Poisson structure and revealed an $L(\mathfrak{gl}_\ell)$ loop algebra symmetry \cite{arutyunovHamiltonianStructureSpin1998}. For the trigonometric model, a Hamiltonian description with Poisson brackets in local coordinates and commuting Hamiltonians was obtained by quasi-Hamiltonian reduction as the multiplicative quiver variety of a framed Jordan quiver~\cite{chalykhHamiltonianFormulationTrigonometric2020}. A trigonometric real form was subsequently constructed by reducing a spin extension of the Heisenberg double~\cite{faironTrigonometricRealForm2021}. Poisson reduction of a related Heisenberg double also gives the hyperbolic spin Ruijsenaars--Schneider model and makes its Poisson--Lie symmetry deforming the loop algebra $L(\mathfrak{gl}_\ell)$ manifest~\cite{arutyunovHyperbolicSpinRuijsenaarsSchneider2020}. Quantum Hamiltonian reduction of the cotangent bundle gives the algebra of quantum observables for the rational spin Ruijsenaars--Schneider model \cite{arutyunovQuantizedQuiverVarieties2026}.

More recently, approaching the spin Ruijsenaars--Schneider models through Coulomb branch constructions has resulted in their quantization in the trigonometric, hyperbolic, and elliptic cases as well. For the trigonometric/hyperbolic model, the Poisson structure and Hamiltonian were identified with those of the $K$-theoretic Coulomb branch of the necklace quiver \cite{arutyunovSpinRuijsenaarsSchneiderModels2026}. Building on this identification, the model with $N$ particles and $\ell$ polarizations was quantized using $L$-operators constructed from abelianized monopole operators. Their algebra produces commuting Hamiltonians that admit a description in terms of generalized Macdonald operators and yields the quantum algebra and equations of motion of the physical spin variables \cite{arutyunovQuantumTrigonometricSpin2026}.

The quantization of the elliptic spin Ruijsenaars--Schneider model with dynamical inhomogeneities comes from the elliptic Coulomb branch of the 5d $\mathcal{N}=1$ necklace quiver gauge theory on $\mathbb R^3\times T^2$ \cite{arutyunovEllipticSpinRuijsenaarsSchneider2026a}. The equations of motion of the inhomogeneous model reduce to those of Krichever and Zabrodin \cite{kricheverSpinGeneralizationRuijsenaarsSchneider1995} in the homogeneous limit. However, the dynamical inhomogeneities are essential to the Jacobi identity of the Poisson structure before taking that limit. Independently, the Hamiltonian structure of the elliptic spin Ruijsenaars--Schneider model has been obtained by Poisson reduction of an affine Heisenberg double extended by an affine oscillator manifold and the resulting brackets and Hamiltonian agree with those from the elliptic Coulomb branch \cite{arutyunovEllipticSpinRuijsenaarsSchneider2026}. In a separate line of development, an elliptic Ruijsenaars--Schneider chain and its field analogue were constructed, with the latter related to elliptic families of solutions of the two-dimensional Toda lattice~\cite{zabrodinFieldAnalogueRuijsenaarsSchneider2022}. An inhomogeneous Ruijsenaars chain was subsequently described within the framework of relativistic elliptic Gaudin models~\cite{truninaLaxEquationsRelativistic2022}. Related $R$-matrix methods have also produced long-range quantum spin chains based on ${\rm BC}_n$ associative Yang--Baxter equations~\cite{matushkoMatrixRepresentationsrm2026}.

A further perspective on the spin generalization of the Ruijsenaars--Schneider model is provided by the spin Macdonald operators of Cherednik, Uglov, Lamers, Pasquier, and Serban \cite{cherednikInducedRepresentationsDouble1994,uglovTrigonometricCounterpartHaldane1995,lamersSpinRuijsenaarsQdeformedHaldaneShastry2022}, which also possess an elliptic generalization found by Klabbers and Lamers \cite{klabbersDeformedInozemtsevSpin2024,klabbersModularFamiliesElliptic2026}. Comparing their realization with the Hamiltonians coming from the Coulomb branch requires particular care in the treatment of the state space. The latter Hamiltonians initially act on Laurent polynomials in variables associated with the necklace quiver, while the former acts on $(\C^\ell)^{\otimes N}$-valued Laurent polynomials in the particle positions. Establishing the relation between these descriptions is one motivation for the reduction studied below.

In the present paper we examine the hyperbolic quantum spin Ruijsenaars--Schneider model with this question in mind. We first recall its commuting difference operators and then study their action on a reduced state space including spin configurations in $(\C^\ell)^{\otimes N}$. We compare the resulting operators with the construction of Ref.~\cite{lamersSpinRuijsenaarsQdeformedHaldaneShastry2022}. This provides a framework for formulating the asymptotic problem and for investigating how scattering in the quantum hyperbolic spin Ruijsenaars--Schneider model relates to scattering in quantum affine Toda field theory.

The paper is organized as follows. Section~\ref{sec:spinRSmodel} recalls the generalized Macdonald operator Hamiltonians of the hyperbolic spin Ruijsenaars--Schneider model and their quantum loop algebra symmetry. Section~\ref{sec:reduction} constructs the reduced state space, while section~\ref{sec:modular-dual-reduced} introduces commuting modular-dual Hamiltonians on its analytic extension. Section~\ref{sec:spinMacdonald} relates the reduced Hamiltonians to the spin Macdonald construction through a factorizing Drinfeld twist. Section~\ref{sec:phys_hams} defines the physical Hamiltonians. In section~\ref{sec:scattering} we determine the two-particle $S$-matrix and compare the scalar scattering phases of the two commuting Hamiltonians. Appendix~\ref{app:joint-scattering} gives their joint physical scattering eigenfunctions. Section~\ref{sec:comparison} matches the full fundamental scattering matrix and the modular-dual energy with those of affine Toda solitons on the appropriate parameter locus. Section~\ref{sec:fusion} develops the fusion bootstrap for candidate bound states of the hyperbolic spin Ruijsenaars--Schneider model.

\section{The hyperbolic spin Ruijsenaars--Schneider model}\label{sec:spinRSmodel}

We now describe the state space and Hamiltonians of the hyperbolic spin Ruijsenaars--Schneider model \cite{arutyunovQuantumTrigonometricSpin2026}. Let $\Z_\ell = \{ 1,\dots,\ell \}$ denote the ring of integers modulo $\ell$, so we identify $\alpha \equiv \alpha+\ell$. The state space of the hyperbolic spin Ruijsenaars--Schneider model is the following localization of the ring of Laurent polynomials
\begin{equation}
    \mathcal{H} = \C[(Q_i^\alpha)^{\pm 1} \mid i \in  \{ 1,\dots,N \}, \alpha \in \Z_\ell][(Q_i^\alpha-q^n Q_k^\alpha)^{-1} \mid i \neq k, n\in \Z] \eqcolon \C[Q^{\pm 1}]
\end{equation}
Abbreviating the $q$-shift operators by $P_i^\alpha \coloneq q^{Q_i^\alpha \partial_{Q_i^\alpha}}$ and $P_I^\alpha \coloneq \prod_{i \in I} P_i^\alpha$ for a subset $I \subseteq \{ 1,\dots,N \}$, the commuting Hamiltonians for $n \in \N_0$ can be written as generalized Macdonald operators:
\begin{equation}\label{eq:macdonald}
    \begin{aligned}
    S^+[n] &\coloneq t^{-n(n-1)/2} \!\!\!\!\!\!\!\!\!\! \sum_{\substack{I_1,\dots,I_\ell \subseteq \{ 1,\dots,N \} \\ |I_\alpha|=n}} \Bigg( \prod_{\alpha\in\Z_\ell} \frac{\prod_{i \in I_{\alpha-1},k \notin I_\alpha} (Q_i^{\alpha-1}-(\mu^{\alpha-1})^{-1} Q_k^\alpha)}{\prod_{i \in I_{\alpha},k \notin I_\alpha} (Q_i^\alpha-Q_k^\alpha)} \Bigg) \prod_{\alpha\in\Z_\ell} P_{I_\alpha}^\alpha, \\
    S^-[n] &\coloneq t^{n(n-1)/2} \!\!\!\!\!\! \sum_{\substack{I_1,\dots,I_\ell \subseteq \{ 1,\dots,N \} \\ |I_\alpha|=n}} \Bigg( \prod_{\alpha\in\Z_\ell} \frac{\prod_{i \in I_{\alpha+1},k \notin I_\alpha} (Q_i^{\alpha+1}-\mu^\alpha Q_k^\alpha)}{\prod_{i \in I_{\alpha},k \notin I_\alpha} (Q_i^\alpha-Q_k^\alpha)} \Bigg) \prod_{\alpha\in\Z_\ell} (P_{I_\alpha}^\alpha)^{-1}.
    \end{aligned}
\end{equation}
where $\mu^\alpha$ are the spin couplings. We write $t = \prod_{\rho \in \Z_\ell} \mu^\rho$ for the total coupling of the model. As illustrated in Fig.~\ref{fig:paths}, the sum over $I_1,\ldots,I_\ell$ is analogous to a discrete path integral over histories of $n$ excitations: each history contributes a $Q$-dependent weight together with the corresponding product of $q$-shift operators. This defines the quantum hyperbolic spin Ruijsenaars--Schneider model.

\begin{figure}[h]
    \centering
    \begin{tikzpicture}[
        x=1.1cm, y=1.25cm,
        site/.style={circle, draw=black!45, fill=white, inner sep=0pt, minimum size=4pt},
        occ/.style={circle, draw=black, fill=black, inner sep=0pt, minimum size=6.5pt},
        strand/.style={line width=1.4pt, line cap=round},
        every node/.style={font=\small}
      ]
      % ---------------------------------------------------------------
      % Example data: N = 7 particles, n = 3, rows rho = 0,1,2,...,l-1,l
      % I_0 = I_l = {2,4,5}, I_1 = {1,3,6}, I_2 = {2,5,7}, I_{l-1} = {1,4,6}
      % Strand k joins the k-th smallest element of I_{rho-1} to the
      % k-th smallest element of I_rho (order preserving => non-crossing).
      % ---------------------------------------------------------------
      \def\N{7}
      % vertical positions of the drawn levels
      \def\yA{0}   % rho = 0
      \def\yB{1}   % rho = 1
      \def\yC{2}   % rho = 2
      \def\yG{3}   % gap (vdots)
      \def\yD{4}   % rho = l-1
      \def\yE{5}   % rho = l
    
      % periodic identification lines rho = 0 ~ rho = l
      \draw[black!35, dashed, thick] (0.4,\yA) -- (\N+0.6,\yA);
      \draw[black!35, dashed, thick] (0.4,\yE) -- (\N+0.6,\yE);
      % thin guide lines for the other levels
      \foreach \y in {\yB,\yC,\yD}
        \draw[black!12] (0.4,\y) -- (\N+0.6,\y);
    
      % strands (drawn before the sites so that dots sit on top)
      \foreach \col/\a/\b/\c/\d/\e in {
          red!75!black/2/1/2/1/2,
          blue!70!black/4/3/5/4/4,
          green!50!black/5/6/7/6/5}{
        \draw[strand, \col] (\a,\yA) to[out=90,in=-90] (\b,\yB)
                                    to[out=90,in=-90] (\c,\yC);
        \draw[strand, \col, dash pattern=on 3pt off 3pt]
                                    (\c,\yC) to[out=90,in=-90] (\d,\yD);
        \draw[strand, \col] (\d,\yD) to[out=90,in=-90] (\e,\yE);
      }
    
      % lattice sites and occupied sites
      \foreach \y/\set in {\yA/{2,4,5}, \yB/{1,3,6}, \yC/{2,5,7},
                           \yD/{1,4,6}, \yE/{2,4,5}}{
        \foreach \i in {1,...,\N} \node[site] at (\i,\y) {};
        \foreach \i in \set      \node[occ]  at (\i,\y) {};
      }
    
      % vdots in the gap
      \node at (0.05,\yG) {$\vdots$};
      \node at (\N+0.95,\yG) {$\vdots$};
    
      % left labels: rho
      \foreach \y/\lab in {\yA/0, \yB/1, \yC/2, \yD/\ell-1, \yE/\ell}
        \node[anchor=east] at (0.3,\y) {$\rho=\lab$};
    
      % right labels: the sets
      \foreach \y/\lab in {\yB/I_1, \yC/I_2, \yD/I_{\ell-1}}
        \node[anchor=west] at (\N+0.7,\y) {$\lab$};
      \node[anchor=west] at (\N+0.7,\yA) {$I_0\equiv I_\ell$};
      \node[anchor=west] at (\N+0.7,\yE) {$I_\ell \equiv I_0$};
    
      % periodicity arrow
      %\draw[-{Stealth[length=2.2mm]}, black!60, thick]
      %  (\N+1.85,\yE) to[out=-20,in=20]
      %    node[midway, right, align=left, black] {$\rho\sim\rho+\ell$}
      %  (\N+1.85,\yA);
    
      % horizontal axis
      \draw[-{Stealth[length=2mm]}, thick] (0.4,-0.65) -- (\N+0.7,-0.65)
        node[right] {$i$};
      \foreach \i in {1,...,6}
        \draw (\i,-0.58) -- (\i,-0.72) node[below] {$\i$};
      \draw (\N,-0.58) -- (\N,-0.72) node[below] {$N$};
    
      % vertical axis
      \draw[-{Stealth[length=2mm]}, thick] (-1.25,-0.2) -- (-1.25,\yE+0.5)
        node[above] {$\rho\in\mathbb{Z}_\ell$};
    \end{tikzpicture}
    \caption{The Hamiltonians $S^\pm[n]$ are defined by a sum over sequences $I_1,\dots,I_\ell$ of subsets of $\{ 1,\dots,N \}$ with cardinality $n$. Such a sequence of subsets may be visualized as a collection of $n$ excitations traveling along non-intersecting paths as depicted above in the case $N=7$ and $n=3$. Such a path carries a $Q$-dependent amplitude and effects a $q$-shift in all of the variables $Q_i^\alpha$ where an excitation lives.}
    \label{fig:paths}
\end{figure}
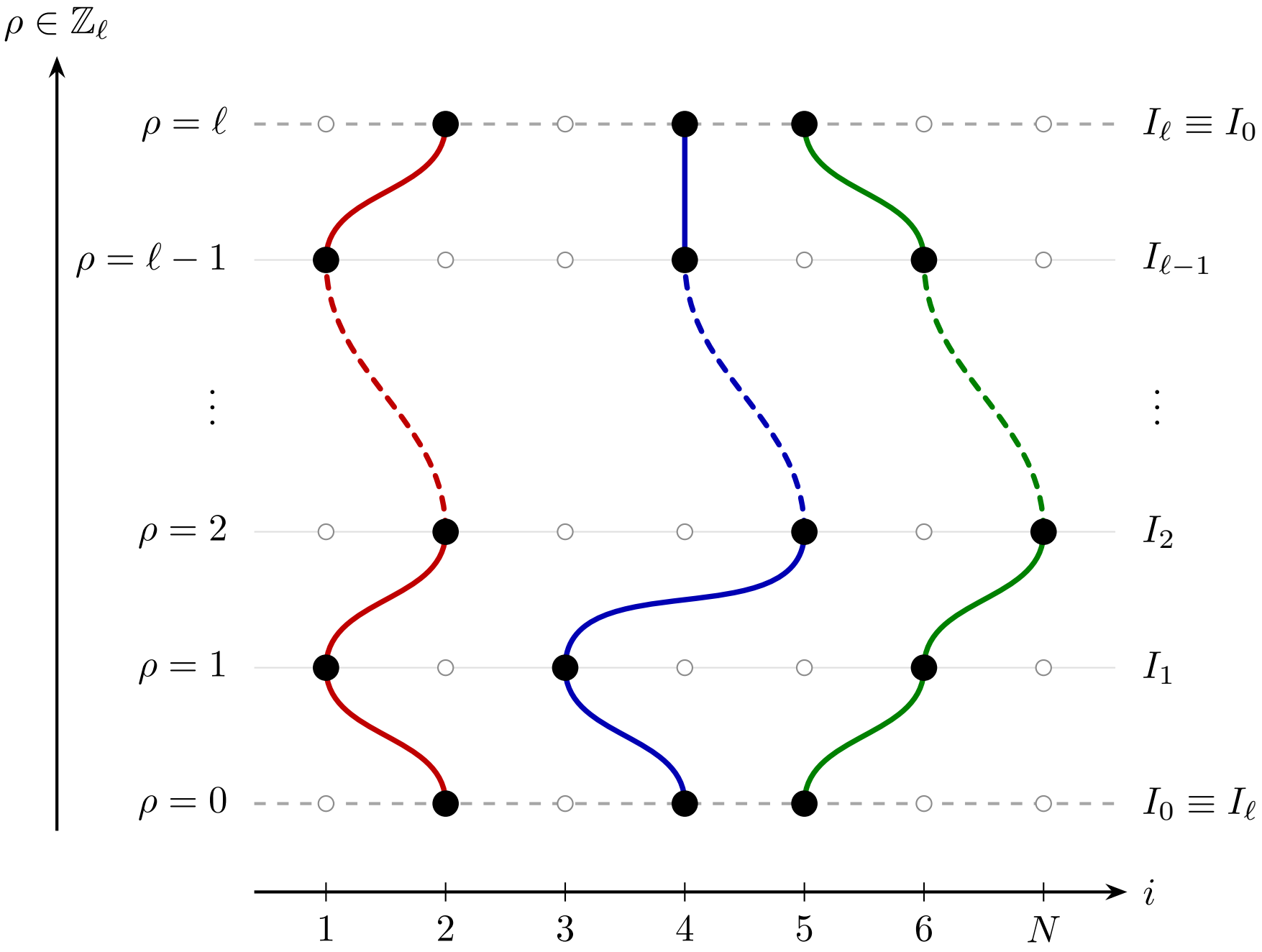

\begin{lemma}
    The Hamiltonians $S^\pm[n]$ preserve the space of Laurent polynomials invariant under the action of $W = S_N^{\times \ell}$, where the $\alpha$th factor $S_N$ permutes the variables $Q_i^\alpha$ for $i \in \{ 1,\dots, N \}$.
\end{lemma}

\noindent \textit{Proof.} First observe that $S^\pm[n]$ commutes with the action of $W$, since $W$ simply permutes the summands of the sum over sequences of subsets $I_1,\dots,I_\ell$. Consider a $W$-invariant Laurent polynomial $f \in \C[(Q_i^\alpha)^{\pm 1} \mid i \in \{ 1,\dots,N \}, \alpha \in \Z_\ell]$. Due to the structure of the denominators of the coefficients in $S^\pm[n]$, we can write
\begin{equation}
    S^\pm[n] f = \frac{g}{\Delta}, \qquad \Delta = \prod_{\alpha \in \Z_\ell} \prod_{i < j} (Q_i^\alpha-Q_j^\alpha),
\end{equation}
where $g$ is some Laurent polynomial. We then find
\begin{equation}\label{g_over_Delta}
    w \cdot \frac{g}{\Delta} = w \cdot S^\pm[n] f = S^\pm[n](w \cdot f) = S^\pm[n] f = \frac{g}{\Delta}.
\end{equation}
for $w \in W$. Since \(w\cdot\Delta=\operatorname{sgn}(w)\Delta\), equation
\eqref{g_over_Delta} implies
\(w\cdot g=\operatorname{sgn}(w)g\). In particular, let
\(\tau_{ij}^{\alpha}\in W\) exchange \(Q_i^\alpha\) and
\(Q_j^\alpha\). Then \(\tau_{ij}^{\alpha}g=-g\). Setting
\(Q_i^\alpha=Q_j^\alpha\) gives \(g=0\), so
\(Q_i^\alpha-Q_j^\alpha\) divides \(g\). This holds for every
\(\alpha\) and every \(i<j\). Since these factors are pairwise
nonassociated irreducibles in the Laurent polynomial ring, their
product \(\Delta\) divides \(g\). Consequently,
\(S^\pm[n]f=g/\Delta\) is a \(W\)-invariant Laurent polynomial.
\qed{}

\medskip

It follows that the Hamiltonians $S^\pm[n]$ have a well-defined action on \emph{physical states}, which are those Laurent polynomials in the variables $Q_i^\alpha$ which are invariant under the action of $W$. We refer to $W$ as the \emph{particle exchange symmetry}.

The commutativity of the difference operators $S^\pm[n]$ is one aspect of integrability. Notably, the spin model also has a larger non-commutative algebra of observables commuting with the Hamiltonians $S^\pm[n]$. At the classical level, the corresponding hyperbolic spin Ruijsenaars--Schneider model has a Poisson--Lie symmetry deforming the loop algebra $L(\mathfrak{gl}_{\ell})$, which accounts for the superintegrability of the model. In the construction of the quantum hyperbolic spin Ruijsenaars--Schneider model from the quantized $K$-theoretic Coulomb branch algebra of the necklace quiver, the relevant symmetry is described by the horizontal quantum loop algebra $U_q(\dot{\mathfrak{gl}}_{\ell})$ of the quantum toroidal algebra $U_q(\ddot{\mathfrak{gl}}_{\ell})$ which has a map to the quantized $K$-theoretic Coulomb branch algebra of the necklace quiver.

The quantum loop algebra $U_q(\dot{\mathfrak{gl}}_{\ell})$ has an RTT presentation with generating matrices
\begin{equation}
    T^\pm(u) = \sum_{\alpha,\beta=1}^\ell \sum_{r \geq 0} T^\pm[r]^{\alpha\beta} u^{\mp r} e_{\alpha\beta},
\end{equation}
where $e_{\alpha\beta}$ are the matrix units of
$\operatorname{End}(\mathbb C^\ell)$. Let $R(u)$ denote the standard $U_q(\dot{\mathfrak{gl}}_\ell)$ trigonometric $R$-matrix. The defining relations of $U_q(\dot{\mathfrak{gl}}_{\ell})$ then take the form
\begin{align}
    R_{12}(u/v) T^\pm_1(u) T^\pm_2(v) &= T^\pm_2(v) T^\pm_1(u) R_{12}(u/v), \label{eq:spin-rs-rtt-same} \\
    R_{12}(u/v) T^-_1(u) T^+_2(v) &= T^+_2(v) T^-_1(u) R_{12}(u/v). \label{eq:spin-rs-rtt-mixed}
\end{align}
Here, the subscripts $1$ and $2$ designate the two auxiliary spaces.

A distinguished element of $U_q(\dot{\mathfrak{gl}}_{\ell})$ is the \emph{quantum determinant}, denoted by $\operatorname{qdet} T^\pm(u)$. It is the $q$-deformed determinant obtained by fusing $\ell$ copies of $T^\pm(u)$ at appropriately shifted spectral parameters and projecting onto the one-dimensional $q$-antisymmetric representation. Its coefficients are central in the quantum loop algebra. Writing
\begin{equation}
    \operatorname{qdet}T^\pm(u) = \sum_{r \geq 0} \operatorname{qdet}^{\pm}[r] u^{\mp r},
\end{equation}
and mapping $\operatorname{qdet}^{\pm}[1]$ to the quantized $K$-theoretic Coulomb branch gives the particularly useful identification
\begin{equation}
    \operatorname{qdet}^{\pm}[1] \mapsto q^{\mp 1/2} (1-t^{\mp 1})S^\pm[1].
\end{equation}
Consequently, the defining Hamiltonians $S^\pm[1]$ commute with the entire horizontal quantum loop algebra. A maximal commutative subalgebra of the horizontal quantum loop algebra is given by the \emph{Bethe subalgebra}, which is expected to provide a maximal family of commuting Hamiltonians ensuring superintegrability.

\section{Reduction of the model}\label{sec:reduction}

The hyperbolic spin Ruijsenaars--Schneider model of the previous section describes particles carrying non-compact spin degrees of freedom. We now describe the reduction of the model where each particle instead carries spin degrees of freedom valued in the fundamental representation $\C^\ell$.

To this end, we define a \emph{spin state} to be a tuple $\boldsymbol{\alpha} = (\alpha_1,\dots,\alpha_N) \in \Z_\ell^N$. Any spin state $\boldsymbol{\alpha}$ defines an ideal $\mathcal{J}_{\boldsymbol{\alpha}}$ in the ring $\mathcal{H} = \C[Q^{\pm 1}]$ with the $N\ell$ generators
\begin{equation}\label{eq:ideal_rel}
    Q_i^\alpha-q^{\delta(\alpha_i=\alpha)} \mu^{\alpha-1} Q_i^{\alpha-1}, \qquad i \in \{ 1,\dots,N \}, \ \alpha \in \Z_\ell.
\end{equation}
Here, $\delta(P)$ denotes the indicator function, giving $1$ if the proposition $P$ is true and $0$ otherwise. To be concrete, an arbitrary element $f \in  \mathcal{J}_{\boldsymbol\alpha}$ is a finite sum of the form
\begin{equation}
    f(Q)=
 \sum_{i=1}^{N}\sum_{\alpha\in\mathbb Z_\ell}
 h_i^\alpha(Q)
 \left(
   Q_i^\alpha
   -q^{\delta(\alpha_i=\alpha)}
    \mu^{\alpha-1}Q_i^{\alpha-1}
 \right),
 \qquad h_i^\alpha(Q) \in \mathcal H.
\end{equation}
Thus $\mathcal J_{\boldsymbol\alpha}$ imposes, for each particle $i$, relations among its variables $Q_i^\alpha$, with an extra factor of $q$ recording whether $\alpha=\alpha_i$. To be able to recover the spin state $\boldsymbol\alpha$ from these relations, we require $q \neq 1$.

Going once around the $\mathbb Z_\ell$ cycle by repeated use of the relations \eqref{eq:ideal_rel} shows that $(1-qt)Q_i^\ell\in \mathcal J_{\boldsymbol\alpha}$. Since $Q_i^\ell$ is invertible in $\mathcal H$, the ideal is proper only if $t=q^{-1}$, which we assume henceforth. We then have the following

\begin{lemma}
    The Hamiltonians $S^\pm[n]$ leave the ideal $\mathcal{J} \coloneq \bigcap_{\boldsymbol{\alpha} \in \Z_\ell^N} \mathcal{J}_{\boldsymbol{\alpha}}$ invariant.
\end{lemma}

\noindent \textit{Proof.} Write
\begin{equation}\label{cP}
    S^\pm[n] = \sum_{\substack{I_1,\dots,I_\ell \subseteq \{ 1,\dots,N \} \\ |I_\alpha|=n}} c_{I_1,\dots,I_\ell}^\pm[n] \prod_{\alpha \in \Z_\ell} (P_{I_\alpha}^\alpha)^{\pm 1}.
\end{equation}
We show that each summand in \eqref{cP} maps $\mathcal{J}$ into $\mathcal J_{\boldsymbol\beta}$ for any given $\boldsymbol{\beta}$. Fix
\(\boldsymbol\beta\in\mathbb Z_\ell^N\) and a sequence
\(\boldsymbol{I}=(I_1,\ldots,I_\ell)\), and write
\begin{equation}
T_{\boldsymbol{I}}^{\pm}
  :=\prod_{\alpha\in\mathbb Z_\ell}(P_{I_\alpha}^{\alpha})^{\pm1},
\qquad
c_{\boldsymbol{I}}^{\pm}:=c_{I_1,\ldots,I_\ell}^{\pm}[n].
\end{equation}
Under the inverse shift, a generator of 
\(\mathcal J_{\boldsymbol\beta}\)
is mapped to
\begin{equation}
 (T_{\boldsymbol{I}}^{\pm})^{-1}
 \bigl(Q_i^\alpha
       -q^{\delta(\beta_i=\alpha)}
        \mu^{\alpha-1}Q_i^{\alpha-1}\bigr)
 =q^{\mp\delta(i\in I_\alpha)}
 \bigl(Q_i^\alpha
       -q^{\epsilon_i^\alpha}
        \mu^{\alpha-1}Q_i^{\alpha-1}\bigr),
        \label{T_action}
        \end{equation}      
where we defined
\begin{equation}                                          
 \epsilon_i^\alpha
 :=\delta(\beta_i=\alpha)
   \pm\delta(i\in I_\alpha)
   \mp\delta(i\in I_{\alpha-1}).                         
   \label{exponent_of_q}
\end{equation}
The prefactor in \eqref{T_action} is invertible and therefore does not affect the ideal generated by these expressions. For the $\epsilon_i^\alpha$, the sum over $\alpha$ telescopes, giving $\sum_{\alpha\in\mathbb Z_\ell}\epsilon_i^\alpha=1$.
\smallskip

Consider first \(S^+[n]\). There are two cases.

\begin{enumerate}[label=(\roman*)]
\item Suppose that \(\epsilon_i^\alpha\in\{0,1\}\) for
every \(i\) and \(\alpha\). Since
\(\sum_{\alpha\in\mathbb Z_\ell}\epsilon_i^\alpha=1\),
for each \(i\) there is a unique
\(\alpha_i\in\mathbb Z_\ell\) such that
\(\epsilon_i^\alpha=\delta(\alpha_i=\alpha)\).
Writing \(\boldsymbol\alpha=(\alpha_1,\ldots,\alpha_N)\),
equation \eqref{T_action} gives
\[
  (T_{\boldsymbol I}^{+})^{-1}\mathcal J_{\boldsymbol\beta}
  =\mathcal J_{\boldsymbol\alpha}.
\]
Equivalently, \(T_{\boldsymbol I}^{+}\mathcal J_{\boldsymbol\alpha}=\mathcal J_{\boldsymbol\beta}\). Since \(f\in \mathcal J\subseteq \mathcal J_{\boldsymbol\alpha}\), it follows that \(T_{\boldsymbol I}^{+}f\in \mathcal J_{\boldsymbol\beta}\). Multiplication by \(c_{\boldsymbol I}^{+}\) then gives \(c_{\boldsymbol I}^{+}T_{\boldsymbol I}^{+}f \in \mathcal J_{\boldsymbol\beta}\).

\item Suppose that some \(\epsilon_i^\alpha\) does not
belong to \(\{0,1\}\). Its only other possible values are
\(-1\) and \(2\). Moreover, if a value \(2\) occurs, a value
\(-1\) must also occur, because
\(\sum_{\alpha\in\mathbb Z_\ell}\epsilon_i^\alpha=1\).
We may therefore choose \(i,\alpha\) with
\(\epsilon_i^\alpha=-1\). For the plus sign in \eqref{exponent_of_q}, this means
\[
  \beta_i\ne\alpha,\qquad
  i\in I_{\alpha-1},\qquad i\notin I_\alpha.
\]
The factor of the numerator of \(c_{\boldsymbol I}^{+}\) corresponding to the index \(\alpha\) then contains the factor
\[
  Q_i^{\alpha-1}-(\mu^{\alpha-1})^{-1}Q_i^\alpha
  =-(\mu^{\alpha-1})^{-1}
    \bigl(Q_i^\alpha-\mu^{\alpha-1}Q_i^{\alpha-1}\bigr).
\]
Since \(\beta_i\ne\alpha\), the expression in parentheses
is a generator of \(\mathcal J_{\boldsymbol\beta}\). Consequently,
\(c_{\boldsymbol I}^{+}\in \mathcal J_{\boldsymbol\beta}\), so
\(c_{\boldsymbol I}^{+}T_{\boldsymbol I}^{+}f
 \in \mathcal J_{\boldsymbol\beta}\) for every \(f\in \mathcal J\).
\end{enumerate}
The proof for \(S^-[n]\) follows the same two cases.
%In case \textup{(i)}, equation \eqref{T_action} again yields \((T_{\boldsymbol I}^{-})^{-1} \mathcal J_{\boldsymbol\beta} = \mathcal J_{\boldsymbol\alpha}\) for a spin state \(\boldsymbol\alpha\). In case \textup{(ii)}, choose \(\epsilon_i^\alpha=-1\) as above. For the minus sign in \eqref{exponent_of_q}, the corresponding conditions are
%\[
%  \beta_i\ne\alpha,\qquad
%  i\in I_\alpha,\qquad i\notin I_{\alpha-1}.
%\]
%Now the numerator of \(c_{\boldsymbol I}^{-}\) at layer \(\alpha-1\) contains \(Q_i^\alpha-\mu^{\alpha-1}Q_i^{\alpha-1}\), which is a generator of \(\mathcal J_{\boldsymbol\beta}\). Thus the corresponding summand of \(S^-[n]\) also maps \(\mathcal J\) into \(\mathcal J_{\boldsymbol\beta}\).
Thus every summand of \(S^\pm[n]\) maps \(\mathcal J\) into \(\mathcal J_{\boldsymbol\beta}\) for all \(\boldsymbol\beta\in\mathbb Z_\ell^N\), and $S^\pm[n]$ preserves $\mathcal{J}$. \qed{}

\bigskip

\noindent Due to this lemma, the Hamiltonians $S^\pm[n]$ have a well-defined action on the quotient space
\begin{equation}
    \mathcal{H}/\mathcal{J} \cong \bigoplus_{\boldsymbol{\alpha} \in \Z_\ell^N} \mathcal{H}/\mathcal{J}_{\boldsymbol{\alpha}},
\end{equation}
where we have used the Chinese remainder theorem for the isomorphism.

We now describe $\mathcal{H}/\mathcal{J}$ more explicitly. To this end, observe that the ideal $\mathcal{J}_{\boldsymbol{\alpha}}$ is the kernel of the surjection
\begin{equation}\label{sigma_action}
    \begin{aligned}
        \sigma_{\boldsymbol{\alpha}}\colon \C[Q^{\pm 1}] &\to \C[X^{\pm 1}] \coloneq \C[X_i^{\pm 1} \mid i \in \{ 1,\dots,N \}][(X_i-q^n X_k)^{-1} \mid i \neq k, n\in \Z] \\
        Q_i^\alpha &\mapsto q^{-\delta(\alpha_i > \alpha)} (\mu^\alpha)^{-1} \cdots (\mu^{\ell-1})^{-1} X_i.
    \end{aligned}
\end{equation}
In particular $Q_i^\ell \mapsto X_i$ and $Q_i^0 \mapsto q^{-1} t^{-1} X_i = X_i$ due to $t = q^{-1}$. It follows that
\begin{equation}
    \mathcal{H}/\mathcal{J} \cong\bigoplus_{\boldsymbol{\alpha} \in \Z_\ell^N} \C[X^{\pm 1}] \cong \mathcal{H}_\textup{red} \coloneq \C[X^{\pm 1}] \otimes (\C^\ell)^{\otimes N}.
\end{equation}
The explicit isomorphism is given by
\begin{equation}
    \begin{aligned}
        \sigma\colon \mathcal{H}/\mathcal{J} &\to \mathcal{H}_\textup{red}, \\
        f(Q) + \mathcal{J} &\mapsto \sum_{\boldsymbol{\alpha} \in \Z_\ell^N} \sigma_{\boldsymbol{\alpha}}(f(Q)) |\boldsymbol{\alpha}\rangle,
    \end{aligned}
\end{equation}
with $|\boldsymbol{\alpha}\rangle \coloneq e_{\alpha_1} \otimes \cdots \otimes e_{\alpha_N}$, where $e_\alpha$ for $\alpha \in \Z_\ell$ is the $\alpha$th standard basis vector of $\C^\ell$.

We now determine the inverse isomorphism $\sigma^{-1}$. Let
\begin{equation}
    \varphi_{\boldsymbol{\alpha}}(Q) \coloneq \prod_{i=1}^N \varphi_i^{\alpha_i}(Q), \qquad \varphi_i^\alpha(Q) \coloneq \frac{Q_i^{\alpha}-\mu^{\alpha-1} Q_i^{\alpha-1}}{(q-1) \mu^{\alpha-1} Q_i^{\alpha-1}}.
\end{equation}
Then $\sigma_{\boldsymbol{\beta}}(\varphi_{\boldsymbol{\alpha}}) = \delta_{\boldsymbol{\alpha\beta}}$. Therefore, the inverse isomorphism is
\begin{equation}
    \begin{aligned}
        \sigma^{-1}\colon \mathcal{H}_\textup{red} &\to \mathcal{H}/\mathcal{J}, \\
        f(X) |\boldsymbol{\alpha}\rangle &\mapsto f(Q^\ell) \varphi_{\boldsymbol{\alpha}}(Q) + \mathcal{J}.
    \end{aligned}
\end{equation}
In this way, we have defined the reduced hyperbolic spin Ruijsenaars--Schneider model with the state space $\mathcal{H}_\textup{red}$ and the Hamiltonians $S_\textup{red}^\pm[n] \coloneq \sigma S^\pm[n] \sigma^{-1}$.

We next examine the particle exchange symmetry. Of the action of $W = S_N^{\times \ell}$ on $\C[Q^{\pm 1}]$, only the diagonal subgroup preserves the ideal $\mathcal{J}$ and therefore descends  to the reduced state space $\mathcal{H}_\textup{red}$. Let $S_{ij}$ denote the element of the diagonal subgroup of $W$ which exchanges the particle labels $i$ and $j$ equally for all superscripts $\alpha$. The operators $S^\pm[n]$ commute with this exchange
\begin{equation}
    S_{ij} S^\pm[n] = S^\pm[n] S_{ij}.
\end{equation}
Under the isomorphism $\sigma$, the particle exchange operator $S_{ij}$ acts on the reduced state space as 
\begin{equation}\label{exchange_before_twist}
    \sigma S_{ij} \sigma^{-1} = s_{ij} P_{ij},
\end{equation}
where $s_{ij}$ exchanges the variables $X_i$ and $X_j$, while $P_{ij}$ exchanges the corresponding tensor factors of  $(\C^\ell)^{\otimes N}$. Consequently, the reduced Hamiltonians $S_\textup{red}^\pm[n]$ commute with the exchange operator $s_{ij} P_{ij}$, which simultaneously exchanges particle positions and their spin states. We may therefore restrict to the subspace of $\mathcal{H}_\textup{red}$ invariant under all exchange operators $s_{ij} P_{ij}$. We call these invariant states
\emph{physical states} of the reduced model. Physical states are exactly the states relevant to scattering, since they allow an identification of states between different asymptotic regions.

\section{Modular-dual Hamiltonians of the reduced model}
\label{sec:modular-dual-reduced}
The reduction of section \ref{sec:reduction} yields Hamiltonians which are matrix-valued difference operators on $\mathcal H_{\mathrm{red}} = \mathbb C[X^{\pm1}]\otimes(\mathbb C^\ell)^{\otimes N}$. In the spinless case, it is well-known that the Hamiltonians of the hyperbolic Ruijsenaars--Schneider model possess two natural length scales: the imaginary period of the coefficient functions and the size of the difference operator shifts. Exchanging these two length scales leads to a second commuting family, called the modular-dual Hamiltonians \cite{ruijsenaarsFirstOrderAnalytic1997,hallnasJointEigenfunctionsRelativistic2017}. The actual necessity of introducing the modular-dual Hamiltonians is explained as follows. The eigenproblem for the original Hamiltonians of the hyperbolic Ruijsenaars--Schneider model is an $\I\hbar$-difference equation and therefore does not have a unique solution, since any eigenfunction can be multiplied with an arbitrary $\I\hbar$-periodic function. For irrational $\hbar$, this freedom, however, can be fixed by requiring the eigenfunction to be a joint eigenfunction of both the original and modular-dual Hamiltonians.\footnote{When $\hbar$ is rational, as on the root-of-unity locus considered in section \ref{sec:comparison}, non-constant multipliers periodic under both shifts remain. In the scattering analysis below we use the particular joint eigenfunctions constructed and normalized in the appendix.} We now introduce the modular-dual Hamiltonians of the hyperbolic spin Ruijsenaars--Schneider model on an analytic extension of the reduced space.
\smallskip

Write $X_i=e^{2\pi x_i}$ and fix logarithmic lifts $q=e^{-2\pi \I\hbar}$ and $t^{1/2} = e^{-\pi \I\gamma}$ with $0 < \hbar < 1$ and $0 < \gamma < 1+\hbar$, which is the range of parameters set up in \cite{hallnasJointEigenfunctionsRelativistic2012}. The shift operators occurring in $S^\pm_{\mathrm{red}}[n]$ change the additive variables $x_i$ by integer multiples of $\I\hbar$. Define the modular-dual variables, parameters, and shift operators by
\begin{equation}
 \mathsf X_i=e^{2\pi x_i/\hbar},\quad
 \mathsf q=e^{-2\pi \I/\hbar},\quad
 \mathsf t=e^{-2\pi \I\gamma/\hbar},\quad
 (\mathsf P_i f)(x)
   =f(x_1,\ldots,x_i-\I,\ldots,x_N).
 \label{eq:dual-reduced-variables}
\end{equation}
Thus $\P_i\X_i=\q\,  \X_i\P_i$. The fractional powers $\X_i=X_i^{1/\hbar}$ are defined through the additive coordinates. For generic $\hbar$, they do not belong to the Laurent polynomial ring. We therefore consider a space $\mathscr A_{\mathrm{an}}$ of meromorphic functions on the logarithmic cover that is stable under the following modular-dual Hamiltonians, acting as the identity on
\((\mathbb C^\ell)^{\otimes N}\):
\begin{align}
 \moddual{\hspace{-0.3mm}S}_\textup{red}^\pm[n]
  &:=
  \t^{\mp n(n-1)/2}
  \sum_{\substack{I\subseteq\{1,\ldots,N\}\\ |I|=n}}
  \prod_{\substack{i\in I\\j\notin I}}
     \frac{\X_i-\t^{\mp 1}\X_j}
          {\X_i-\X_j}
  \prod_{i\in I} \P_i^{\pm 1},
 \label{eq:dual-reduced-plus}%\\
 %\moddual{\hspace{-0.3mm}S}_\textup{red}^-[n]
 % &:=
 % \t^{n(n-1)/2}
 % \sum_{\substack{I\subseteq\{1,\ldots,N\}\\ |I|=n}}
 % \prod_{\substack{i\in I\\j\notin I}}
 %    \frac{\X_i-\t\,\X_j}
 %         {\X_i-\X_j}
 % \prod_{i\in I}\P_i^{-1}.
 %\label{eq:dual-reduced-minus}
\end{align}
We remark that these are just the ordinary spinless Macdonald operators in the modular-dual variables. Importantly, we see that the choice of the logarithmic lifts $\hbar$ and $\gamma$ determines the joint eigenproblem through the modular-dual Hamiltonians.
\smallskip

The operators within the family $S_\textup{red}^\pm[n]$ and the modular-dual family $ \moddual{\hspace{-0.3mm}S}_\textup{red}^\pm[n]$ each commute by the Macdonald difference operator identities. The commutativity of the modular-dual family $ \moddual{\hspace{-0.3mm}S}_\textup{red}^\pm[n]$ with the family $S_\textup{red}^\pm[n]$ follows directly from the choice of periods. Concretely, a $q$-shift operator leaves every $\X_j$ fixed. Conversely, a $\q$-shift operator leaves every $X_j$ fixed. The two sets of shift operators also commute. Each summand of $S_{\mathrm{red}}^\pm[n]$ is a matrix-valued coefficient depending on $X_1,\dots,X_N$, followed by a $q$-shift operator. Each summand of $\moddual{\hspace{-0.3mm}S}_{\mathrm{red}}^\pm[n]$ has a scalar coefficient depending on $\X$, followed by a $\q$-shift operator. Their summands therefore commute term by term, giving the identities
\begin{equation}
 [S^\pm_{\mathrm{red}}[n],\moddual{\hspace{-0.3mm}S}_{\mathrm{red}}^\pm[m]] = [S^\pm_{\mathrm{red}}[n],\moddual{\hspace{-0.3mm}S}_{\mathrm{red}}^\mp[m]] = 0,
 \qquad 0\leq n,m\leq N.
 \label{eq:dual-reduced-mixed-commutation}
\end{equation}
Since the modular-dual Hamiltonians are invariant under simultaneous permutations of the $\X_i$, they also commute with the particle exchange operators $s_{ij} P_{ij}$ in \eqref{exchange_before_twist}. They consequently preserve the subspace of physical states.

We remark that the analytic extension of the state space is essential for a nontrivial action of the modular-dual Hamiltonians. The dual operators act trivially, up to scalar eigenvalues, on the
original Laurent-polynomial state space.  Indeed, a modular-dual shift
\(x_i\mapsto x_i- \I \) leaves \(X_i=e^{2\pi x_i}\) unchanged and therefore
leaves every Laurent polynomial in the \(X_i\) unchanged.  Summing the
coefficients of each Macdonald operator then gives its eigenvalue on
the constant function.  Consequently, on this subspace the dual
operators are scalar operators, despite the nonconstant appearance of
their individual coefficients.  Their nontrivial spectral action
emerges on the analytic extension: for example, a modular-dual shift
multiplies a plane wave \(e^{\I kx}\) by \(e^{\pm k}\).  Such
logarithmic dependence is essential for the dual scattering problem.

\section{Comparison with spin Macdonald operators}\label{sec:spinMacdonald}

We compare the reduced model of the preceding section with the spin Macdonald operators introduced by Cherednik \cite{cherednikInducedRepresentationsDouble1994} and  studied in \cite{uglovTrigonometricCounterpartHaldane1995,lamersSpinRuijsenaarsQdeformedHaldaneShastry2022}. These operators  act on the state space $\mathcal{H}_\textup{red}$ and are defined for generic, independent parameters $t$ and $q$. The two constructions differ, however, in their choice of physical subspace. In our reduced model, physical states are invariant under $s_{ij}P_{ij}$; for the spin Macdonald operators, they are invariant under $s_{ij} \check R_{ij}(X_j/X_i)$, where $\check R(u) = PR(u)$. Here $R(u)$ is the standard trigonometric $U_t(\dot{\mathfrak{gl}}_\ell)$ $R$-matrix in the homogeneous gradation, normalized as follows:

\begin{equation}
    \begin{aligned}
        R(u)
        ={}& \sum_{\alpha \in \Z_\ell} e_{\alpha\alpha} \otimes e_{\alpha\alpha} + \frac{t^{1/2}(u-1)}{tu-1} \sum_{\alpha \neq \beta} e_{\alpha\alpha} \otimes e_{\beta\beta} \\
        &+ \frac{t-1}{tu-1} \sum_{\alpha < \beta} e_{\alpha\beta} \otimes e_{\beta\alpha} + \frac{(t-1)u}{tu-1} \sum_{\alpha > \beta} e_{\alpha\beta} \otimes e_{\beta\alpha}.
    \end{aligned}
\end{equation}
%In this normalization $R(1)=P$.
This is the same $R$-matrix as in the RTT presentation of the horizontal quantum loop algebra, except that the quantization parameter is given by $t$. We remark that the Yang--Baxter equation is satisfied for any choice of the branch of $t^{1/2}$.

It turns out that the connection between the particle exchange operators of our reduced model and the model defined by the spin Macdonald operators is provided by the Drinfeld twist
\begin{equation}\label{eq:MStwist}
    F(u) = \sum_{\alpha \leq \beta} e_{\alpha\alpha} \otimes e_{\beta\beta} + \sum_{\alpha > \beta} (e_{\alpha\alpha} \otimes e_{\beta\beta}) R(u)
\end{equation}
found by Maillet and Sanchez de Santos \cite{mailletDrinfeldTwistsAlgebraic1996}. It factorizes the $\check R$-matrix in the sense that
\begin{equation}\label{eq:factorization}
    \check R(u) = F(u^{-1})^{-1} P F(u).
\end{equation}

For $N=2$, after separating the center-of-mass motion, the lowest spin Macdonald operator takes
the form
\begin{align}\label{eq:LPSHamplus}
    D_{t,q}^\textup{spin} &= a_t(Z^{-1}) q^{-Z \partial_Z} + a_t(Z) \check R(Z) q^{Z \partial_Z} \check R(Z^{-1}), \qquad a_t(Z) = t^{-1/2} \frac{t Z-1}{Z-1},
\end{align}
where $Z=X_1/X_2$ is the relative particle coordinate. Note that in the spinless case $\ell=1$, $D_{t,q}^\textup{spin}$ reduces to the ordinary Macdonald operator $D_{t,q}$. 
\smallskip

To compare the Hamiltonian of the reduced model with the spin Macdonald operators \(D^{\rm spin}_{t,q}\), we first compare their respective particle exchange operators. To this end, let $M(Z) \coloneq F(Z^{-1})$. In the reduced model, simultaneous exchange of the two particle coordinates and spin factors acts on a spin-valued function as $(s_{12} P_{12} f)(Z) = P_{12} f(Z^{-1})$. Conjugating this action by $M$ gives
\begin{align}
 (M^{-1}s_{12} P_{12} M f)(Z)
 &=M(Z)^{-1} P_{12} M(Z^{-1})f(Z^{-1}) \notag\\
 &=F(Z^{-1})^{-1} P_{12} F(Z)f(Z^{-1})
 =\check R(Z) f(Z^{-1}),
 \label{eq:twist-exchange-action}
\end{align}
where \eqref{eq:factorization} was used.  The argument of the matrix on the right of $P_{12}$ changes from \(Z^{-1}\) to \(Z\) because $s_{12}$ exchanges the particle coordinates. It follows that conjugation by $M(Z)$ maps the ordinary exchange condition of the reduced model to the braided exchange condition of the spin Macdonald model.

This suggests
comparing $D_{t,q}^\textup{spin}$
with the reduced operators $S_\textup{red}^\pm[1]$ after twisting by \eqref{eq:MStwist}.
Remarkably, by a direct calculation for $\ell=1,2,3,4$, at  $t = q^{-1}$, we find %agreement between the Hamiltonians of our reduced model and the spin Macdonald operator. Namely,
\begin{equation}\label{compare_S_to_D}
    F(Z^{-1})^{-1} S_\textup{red}^\pm[1] F(Z^{-1}) = q^{\pm 1/2} D_{t,q}^\textup{spin}.
\end{equation}
Here $S_\textup{red}^\pm[1]$ denote the operators after center-of-mass reduction. Thus, equation \eqref{compare_S_to_D} 
establishes an equivalence of these two models at the level of their $N=2$, $n=1$ difference operators 
and also shows that, in the center-of-mass frame, $S_\textup{red}^{+}[1]=q\,  S_\textup{red}^{-}[1]$.

Every modular-dual Hamiltonian
introduced in section~\ref{sec:modular-dual-reduced}
commutes with  the twist $M(Z)$. 
In particular, for the lowest operator
relevant to the two-body relative motion, we have 
\begin{equation}
[D^\textup{spin}_{t,q},\moddual{\hspace{-0.3mm}S}_\textup{red}^\pm[1]]=0,
 \label{eq:dual-spin-macdonald-commutation}
\end{equation}
as an operator identity on the analytic extension of the state space.

\section{Physical Hamiltonians}\label{sec:phys_hams}

Already in the spinless case $\ell=1$, the ordinary Macdonald operator $D_{t,q}$ is not  the physical Hamiltonian of the hyperbolic Ruijsenaars--Schneider model as it is not formally hermitian with respect to the standard hermitian inner product on $L^2((0,\infty),\frac{dZ}{Z})$. Rather, the physical Hamiltonian $H_{t,q}$ is obtained by conjugating the Macdonald operator by the square root of the Ruijsenaars--Macdonald measure
\begin{equation}\label{RM_measure}
    H_{t,q} \coloneq \Delta_{t,q}^{1/2} D_{t,q} \Delta_{t,q}^{-1/2}, \quad \Delta_{t,q} \coloneq \frac{(Z;q)_\infty (Z^{-1};q)_\infty}{(t Z;q)_\infty (tZ^{-1};q)_\infty}, \quad (z;q)_\infty \coloneq \prod_{n=0}^\infty (1-q^n z).
\end{equation}
The infinite product defining $\Delta_{t,q}$ converges for
$|q|<1$. Nevertheless, after conjugation the coefficients of the
difference operator simplify to expressions that can be continued
algebraically to generic values of $q$, including $|q|=1$ wherever
the resulting coefficients are nonsingular. This motivates the
following definition in the spin case:
\begin{equation}\label{H_spin}
    H_{t,q}^\textup{spin} \coloneq \Delta_{t,q}^{1/2} D_{t,q}^\textup{spin} \Delta_{t,q}^{-1/2}.
\end{equation}
Using the identity $\frac{(z;q)_\infty}{(qz;q)_\infty} = 1-z$, we obtain
\begin{equation}\label{shift_conj}
    \Delta_{t,q}^{1/2} q^{\pm Z\partial_Z} \Delta_{t,q}^{-1/2} = a_t(Z^{\pm 1})^{-1/2} q^{\pm Z\partial_Z} a_t(Z^{\mp 1})^{1/2},
\end{equation}
which allows us to write the physical spin Hamiltonian as
\begin{align}\label{eq:physHampl}
    H_{t,q}^\textup{spin} &= a_t(Z^{-1})^{1/2} q^{-Z \partial_Z} a_t(Z)^{1/2} + a_t(Z)^{1/2} \check R(Z) q^{Z \partial_Z} \check R(Z^{-1}) a_t(Z^{-1})^{1/2}.
\end{align}
The asymptotic form of \eqref{eq:physHampl} also determines the two-body
dispersion relation. Set $Z = e^{2\pi x}$. As \(Z\to\infty\), we have
\begin{equation}
a_t(Z)\;\rightarrow\; t^{1/2},
\qquad
a_t(Z^{-1})\; \rightarrow\;  t^{-1/2},
\qquad
\check R(Z)\check R(Z^{-1})\; \rightarrow\; \mathbbm{1}.
\end{equation}
Thus, on asymptotic spin-valued wavefunctions, the Hamiltonian
reduces to
\begin{equation}
H_{t,q}^{\mathrm{spin}}
\;\rightarrow\;
q^{Z\partial_Z}+q^{-Z\partial_Z}.
\end{equation}
With \(q=e^{-2\pi \I\hbar}\), the two terms act on a plane wave as
\begin{equation}
q^{Z\partial_Z}e^{\I kx}
   =e^{\hbar k}e^{\I kx},
\qquad
q^{-Z\partial_Z}e^{\I kx}
   =e^{-\hbar k}e^{\I kx}.
\end{equation}
Consequently, an asymptotic state with wave number $k$ has energy
\begin{equation}\label{Energy_k}
E(k)=2\cosh(\hbar k) = 2 \cosh( \pi \theta),
\qquad \theta \coloneq \frac{\hbar k}{\pi}\, ,
\end{equation}
giving the dispersion relation of the Hamiltonian $H_{t,q}^{\mathrm{spin}}$.
%In particular, the two spin sectors have the same asymptotic dispersion relation and only differ in their scattering phases.
%The conjugation above is chosen to reproduce the standard
%Ruijsenaars--Schneider Hamiltonian in the spinless limit. In the
%spin case, the resulting operator also has a useful formal
%adjointness property when $|q|=|t|=1$.

What makes the Hamiltonian $H_{t,q}^\textup{spin}$ physical is that it is pseudo-hermitian in the parameter regime $|q|=|t|=1$ dictated by the hyperbolic case. Introduce the charge conjugation operator $C = J \otimes J$ acting on the two-particle spin space, where
\begin{equation}
    J \coloneq \sum_{\alpha\in\mathbb Z_\ell} e_{\ell+1-\alpha,\alpha}.
\end{equation}
Thus $J$ reverses the spin labels. We equip the state space with the hermitian inner product
\begin{equation}\label{inner_product}
 \langle\!\langle f,g\rangle\!\rangle \coloneq \int_0^\infty\frac{dZ}{Z} \langle f(Z),g(Z)\rangle,
\end{equation}
where $\langle\cdot,\cdot\rangle$ is the standard hermitian inner product on $\mathbb C^\ell\otimes\mathbb C^\ell$. For $Z>0$ and $|q|=1$, the shifts $q^{\pm Z\partial_Z}$ are formally hermitian. Moreover, for $|t|=1$, we have $\overline{a_t(Z)}=a_t(Z^{-1})$, while the spin $\check R$-matrix satisfies
\begin{equation}
    \check R(Z^{-1})^\dagger = C \check R(Z) C^{-1}.
\end{equation}
It follows from the form of the physical Hamiltonians (\ref{eq:physHampl}) that $H_{t,q}^\textup{spin}$ is formally $C$-pseudo-hermitian:
\begin{equation}
    (H_{t,q}^\textup{spin})^\dagger = C H_{t,q}^\textup{spin} C^{-1}.
\end{equation}

We now consider the modular-dual Hamiltonians of section~\ref{sec:modular-dual-reduced} and apply the conjugation \eqref{RM_measure} to the two-body modular-dual Hamiltonian $\moddual{\hspace{-0.3mm}S}_{\mathrm{red}}^\pm[1]$ in the center-of-mass frame. Introduce the modular-dual coordinate 
\begin{equation}
 \ZZ=Z^{1/\hbar}=e^{2\pi x/\hbar},
 %\qquad
 %\q=e^{-2\pi \I/\hbar},\qquad
 %\t=e^{-2\pi \I\gamma/\hbar}.
\end{equation}
In this coordinate, 
the modular-dual Ruijsenaars--Macdonald measure and coefficient are
\begin{equation}
 \Delta_{\t,\q}(\ZZ)
 =
 \frac{
   (\ZZ;\q)_\infty
   (\ZZ^{-1};\q)_\infty
 }{
   (\t\ZZ;\q)_\infty
   (\t\ZZ^{-1};\q)_\infty
 },
 \qquad
 a_{\t}(\ZZ)
 =
 \t^{-1/2}
 \frac{\t\, \ZZ-1}{\ZZ-1}, 
 \label{eq:dual-measure}
\end{equation}
where $\q$ and $\t$ are defined in \eqref{eq:dual-reduced-variables}.
After separation of the centre-of-mass motion, the normalized
spinless modular-dual Macdonald operator is
\begin{equation}
\moddual{\hspace{-0.8mm}D}_{\t,\q}
 =
 a_{\t}(\ZZ^{-1})\, 
 \q^{-\ZZ\frac{\partial}{\partial\ZZ}}
 +
 a_{\t}(\ZZ)\, 
 \q^{\ZZ\frac{\partial}{\partial\ZZ}}.
 \label{eq:dual-macdonald-two-body}
\end{equation}
It acts as the identity on the two-particle spin space. In terms of
the operators of section~\ref{sec:modular-dual-reduced}, its two-body action is
$\t^{1/2}\moddual{\hspace{-0.3mm}S}_{\mathrm{red}}^+[1]
 =\t^{-1/2}\moddual{\hspace{-0.3mm}S}_{\mathrm{red}}^-[1]$.
In complete analogy with \eqref{RM_measure}, \eqref{H_spin}, define the physical modular-dual Hamiltonian as follows:
\begin{equation}
\moddual{\hspace{-0.8mm}H}_{\t,\q}
 \coloneq
 \Delta_{\t,\q}^{\,1/2}\, 
\moddual{\hspace{-0.8mm}D}_{\t,\q}\, \, 
 \Delta_{\t,\q}^{\,-1/2}.
 \label{eq:physical-dual-definition}
\end{equation}
The shift identity used in \eqref{shift_conj}, now applied to
\eqref{eq:dual-measure}, gives the explicit difference expression
\begin{align}
\moddual{\hspace{-0.8mm}H}_{\t,\q}
 ={}&
 a_{\t}(\ZZ^{-1})^{1/2}\, 
 \q^{-\ZZ\frac{\partial}{\partial\ZZ}}\, 
  a_{\t}(\ZZ)^{1/2}
 +
 a_{\t}(\ZZ)^{1/2}
 \q^{\ZZ\frac{\partial}{\partial\ZZ}}\, 
 a_{\t}(\ZZ^{-1})^{1/2}.
 \label{eq:physical-dual-explicit}
\end{align}

The physical modular-dual Hamiltonian $\moddual{\hspace{-0.8mm}H}_{\t,\q}$ commutes with the physical spin Hamiltonian $H_{t,q}^\textup{spin}$. Indeed, a $q$-shift operator changes $x$ by $-\I\hbar$ and leaves $\ZZ=e^{2\pi x/\hbar}$ unchanged. Conversely, a $\q$-shift operator changes $x$ by $-\I$ and leaves $Z=e^{2\pi x}$ unchanged. The shifts commute with one another. All coefficients of $H^{\mathrm{spin}}_{t,q}$, including its matrix part, depend only on $Z$, while the scalar coefficients of $\moddual{\hspace{-0.8mm}H}_{\t,\q}$ depend only on $\ZZ$. Consequently the terms of the two difference operators commute pairwise:
\begin{equation}\label{eq:physical-dual-commutator}
    [H^{\mathrm{spin}}_{t,q}, \moddual{\hspace{-0.8mm}H}_{\t,\q}] = 0.
\end{equation}
Furthermore, \eqref{eq:physical-dual-explicit} is invariant under $Z \leftrightarrow Z^{-1}$. Its shifts leave $Z$, and hence $\check R(Z)$, fixed. It therefore commutes with the braided particle exchange operator.

To determine its dispersion relation, let $x\to+\infty$. Then $\ZZ\to\infty$ and
\begin{equation}
 a_{\t}(\ZZ)\; 
 \rightarrow\; \t^{1/2},
 \qquad
 a_{\t}(\ZZ^{-1})\; 
 \rightarrow\; \t^{-1/2}.
\end{equation}
Thus
\begin{equation}
\moddual{\hspace{-0.8mm}H}_{\t,\q}\; 
 \rightarrow \; 
 \q^{\ZZ\frac{\partial}{\partial\ZZ}}
 +
 \q^{-\ZZ\frac{\partial}{\partial\ZZ}}.
\end{equation}
The two shifts send an asymptotic plane wave $e^{\I kx}$ to $e^{k}e^{\I kx}$ and $e^{-k}e^{\I kx}$, respectively. With the convention $\theta = \frac{\hbar k}{\pi}$, the dual dispersion is
\begin{equation}
\moddual{\hspace{-0.8mm}E}(k)
 =2\cosh(k)
 =2\cosh\!\left(\frac{\pi \theta}{\hbar}\right).
 \label{eq:physical-dual-dispersion}
\end{equation}

\section{Scattering of the spin Macdonald operators}\label{sec:scattering}

In this section, we study the scattering problem for the physical Hamiltonian $H_{t,q}^\textup{spin}$. We first recall the condition that defines physical states. For the spin Macdonald operators, physical states are required to be invariant under the particle exchange operators $s_{ij}\check R(X_j/X_i)$. In the case $N=2$ and the center-of-mass frame, the
action of this operator on a spin-valued function $f(Z)$ is simply
\begin{equation}
    (s_{12} \check R(Z^{-1}) f)(Z) = \check R(Z) f(Z^{-1}).
\end{equation}
Thus the physical state condition requires
\begin{equation}\label{braid_exchange}
    f(Z) = \check R(Z) f(Z^{-1}).
\end{equation}

With this in mind, we observe that the model defined by $H_{t,q}^\textup{spin}$ separates into two independent sectors because the spin part $\check R(Z)$ appearing in the Hamiltonian $H_{t,q}^\textup{spin}$ has $Z$-independent eigenspaces. Its eigenvalue is $1$ on the $t$-symmetric spin subspace, of dimension
$\ell(\ell+1)/2$, and
\begin{equation}\label{eq:rhoZ}
\rho(Z) \coloneq \frac{t-Z}{tZ-1}
\end{equation}
on the $t$-antisymmetric spin subspace, of dimension
$\ell(\ell-1)/2$. We remark that
$\rho(Z^{-1})=\rho(Z)^{-1}$, in agreement with the braiding unitarity of $\check R(Z)$. It follows that
\begin{equation}
    \check R(Z) = \Pi^+ + \rho(Z) \Pi^-,
\end{equation}
where we have used the projectors $\Pi^\pm$ onto the $t$-(anti)symmetric subspaces. Explicitly,
\begin{equation}
    \Pi^+ = \frac{\check R(0)+t\,\mathbbm{1}}{1+t}, \qquad \Pi^- = \frac{\mathbbm{1}-\check R(0)}{1+t}, \qquad (t \neq -1).
\end{equation}
Here, $\mathbbm{1}$ denotes the identity on the two-particle spin space. For $|t|=1$, these projectors satisfy $(\Pi^\pm)^\dagger = C \Pi^\pm C^{-1}$, in agreement with the formal $C$-pseudo-hermiticity discussed in section~\ref{sec:phys_hams}.

The physical state condition now takes a simple form in each sector:
\begin{equation}
\begin{aligned}
    f_+(Z) &= f_+(Z^{-1}), &&f_+(Z) \in \operatorname{im}\Pi^+, \\
    f_-(Z) &= \rho(Z) f_-(Z^{-1}), &&f_-(Z) \in \operatorname{im}\Pi^-.
\end{aligned}
\end{equation}
We will use these conditions when identifying the scattering phase in each sector.

\paragraph{The $t$-symmetric sector.}
On $\operatorname{im} \Pi^+$, each occurrence of $\check R(Z)$ in \eqref{eq:LPSHamplus} acts by \(1\). Consequently, the spin Macdonald operators immediately become spinless Macdonald operators:
\begin{equation}
    \Pi^+ D_{t,q}^\mathrm{spin} \Pi^+ = a_t(Z^{-1})q^{-Z\partial_Z} + a_t(Z)q^{Z\partial_Z} = D_{t,q}.
\end{equation}
Therefore, after conjugating with $\Delta_{t,q}^{1/2}$, the physical Hamiltonian $H_{t,q}^\mathrm{spin}$ in this sector is nothing but the spinless physical Hamiltonian $H_{t,q}$. We repeat that the corresponding physical states obey the ordinary exchange condition $f_+(Z) = f_+(Z^{-1})$.

\paragraph{The $t$-antisymmetric sector.}
On $\operatorname{im} \Pi^-$, the $\check R$-matrices now act by $\rho(Z)$. Applying the commutation relation $q^{Z\partial_Z}f(Z) = f(qZ)q^{Z\partial_Z}$ to (\ref{eq:LPSHamplus}), we obtain
\begin{equation}\label{eq:asym_ham}
    \Pi^- D_{t,q}^\mathrm{spin} \Pi^- = a_t(Z^{-1}) q^{-Z\partial_Z} + a_t(Z) \frac{\rho(Z)}{\rho(qZ)} q^{Z\partial_Z},
\end{equation}
which does not immediately reduce to the Macdonald operator. However, we recall that the physical states in the $t$-antisymmetric sector satisfy
\begin{equation}\label{eq:asym_phys_cond}
    f_-(Z) = \rho(Z) f_-(Z^{-1}) \quad \Leftrightarrow \quad \psi(Z) = \psi(Z^{-1}), \qquad \psi(Z) \coloneq \rho(Z)^{-1/2} f_-(Z).
\end{equation}
To get a well-posed scattering problem for the symmetric wavefunctions $\psi$, we therefore have to conjugate the Hamiltonian by the additional factor $\rho(Z)^{1/2}$. This is made precise by the following considerations.

The coefficient of $q^{Z\partial_Z}$ in \eqref{eq:asym_ham} is
\begin{equation}
    a_t(Z) \frac{\rho(Z)}{\rho(qZ)} = \frac{(Z-t)(qtZ-1)}{t^{1/2}(Z-1)(qZ-t)}.
\end{equation}
Introducing the function
\begin{equation}
    g(Z) \coloneq Z^{1/2}(1-t/Z),
\end{equation}
we have the ratios
\begin{equation}
    \frac{g(Z)}{g(qZ)} = q^{1/2} \frac{Z-t}{qZ-t}, \qquad
    \frac{g(Z)}{g(Z/q)} = q^{1/2} \frac{Z-t}{Z-qt}.
\end{equation}
Removing these ratios from the coefficients of $q^{\pm Z\partial_Z}$, respectively, gives
\begin{equation}
\begin{aligned}
a_t(Z)\frac{\rho(Z)}{\rho(qZ)}
       \frac{g(qZ)}{g(Z)}
 &=\frac{qtZ-1}{(qt)^{1/2}(Z-1)}
   =a_{qt}(Z),\\
a_t(Z^{-1})\frac{g(Z/q)}{g(Z)}
 &=\frac{Z-qt}{(qt)^{1/2}(Z-1)}
   =a_{qt}(Z^{-1}).
\end{aligned}
\end{equation}
We choose the square roots consistently, so that
$(qt)^{1/2}=q^{1/2}t^{1/2}$. Observe that both coefficients are exactly those of the spinless Macdonald operator at the shifted coupling $qt$, giving the following comparison between the spin Macdonald operator with the coupling $t$ and the spinless Macdonald operator with the effective coupling $qt$:
\begin{equation}
    \Pi^- D_{t,q}^\mathrm{spin} \Pi^- = g(Z) \, D_{qt,q} \, g(Z)^{-1}.
\end{equation}

To give a comparison between the physical Hamiltonians, we must also account for the conjugation by the Ruijsenaars--Macdonald measure. The identities
\begin{equation}\label{rhoZ}
    \Delta_{qt,q} = (1-tZ)(1-t/Z) \Delta_{t,q} \qquad \textup{and} \qquad \rho(Z)^{1/2} = \frac{g(Z)}{(1-tZ)^{1/2}(1-t/Z)^{1/2}}
\end{equation}
together show that
\begin{equation}
    \Pi^- H_{t,q}^\textup{spin} \Pi^- = \rho(Z)^{1/2} \, H_{qt,q} \, \rho(Z)^{-1/2}.
\end{equation}
Since $\rho(Z)^{1/2}$ is exactly the conjugation factor dictated by the physical condition in the $t$-antisymmetric sector, we conclude that the scattering phase in the $t$-antisymmetric spin sector with the coupling $t$ coincides with the scattering phase of the spinless model with the effective coupling $qt$.
%The explicit expression for \(h\) implies, with consistent
%square-root branches,
%\begin{equation}
%h(Z)^2=\rho(Z),
%\qquad
%h(Z)h(Z^{-1})=1,
%\qquad
%\rho(Z)h(Z^{-1})=h(Z).
%\end{equation}
%For \(Z>0\) and \(|t|=1\), \(h(Z)\) is a pure phase.

To see this principle in action, let $\psi$ be an eigenfunction of the spinless physical Hamiltonian at the effective coupling $qt$ and write $f_-(Z) = \rho(Z)^{1/2} \psi(Z)$ so that the physical condition reads $\psi(Z) = \psi(Z^{-1})$ as in \eqref{eq:asym_phys_cond}.
%Its physical-state condition, already established above,
%becomes
%\[
%h(Z)\psi(Z)
% =\rho(Z)h(Z^{-1})\psi(Z^{-1})
% =h(Z)\psi(Z^{-1}).
%\]
%Hence \(\): the conjugation by \(h\)
%converts the \(R\)-matrix exchange condition into the ordinary
%exchange condition of the spinless problem.
We observe that if $H_{qt,q} \psi = E \psi$, the conjugation relation implies that $H_{t,q}^\textup{spin} f_- = E f_-$ in the $t$-antisymmetric sector.
%This also makes the asymptotic normalization transparent.
%With the same branch choices,
%\[
%h_0:=\lim_{Z\to0}h(Z)=(-t)^{1/2},
%\qquad
%h_\infty:=\lim_{Z\to\infty}h(Z)=(-t)^{-1/2},
%\qquad
%\rho(\infty)=\frac{h_\infty}{h_0}.
%\]
%When the exchange condition identifies a wave on the
%\(Z\to0\) side with one on the \(Z\to\infty\) side, its factor
%\(\rho(\infty)\) changes the prefactor \(h_0\) precisely into
%\(h_\infty\). 
%The prefactor is then common to the %asymptotic
%amplitudes and cancels in their %ratio. Thus \(h(Z)\) produces
%no additional scattering phase: the %phase in the
%\(t\)-antisymmetric sector is the {\it spinless phase} at coupling
%\(qt\).
To recover the scattering phase, we compare incoming and outgoing waves in the same particle ordering region. Set $Z = e^{2\pi x}$ and write the asymptotics of the spinless wavefunction for $x \to +\infty$ as
\begin{equation}
    \psi(x) \sim A_{\mathrm{in}} e^{-\I kx} + A_{\mathrm{out}} e^{\I kx},
\qquad k>0.
\end{equation}
Since $f_-(x) = \rho(e^{2\pi x})^{1/2} \psi(x)$ and
\begin{equation}
    \varkappa_\infty \coloneq \lim_{Z \to \infty} \rho(Z)^{1/2} = (-t)^{-1/2}
\end{equation}
both coefficients in this region acquire the same factor:
\begin{equation}
    f_-(x) \sim \varkappa_\infty A_{\mathrm{in}} e^{-\I kx} + \varkappa_\infty A_{\mathrm{out}} e^{\I kx}.
\end{equation}
At the effective coupling $qt$, the spinless scattering phase is $A_{\mathrm{out}}/A_{\mathrm{in}}$: the common factor $\varkappa_\infty$ cancels from this ratio.

For clarity, the asymptotic coefficients on the other side carry a different factor. Evenness of $\psi$ implies
\begin{equation}
    f_-(x) \sim \varkappa_0 A_{\mathrm{in}} e^{\I kx} + \varkappa_0 A_{\mathrm{out}} e^{-\I kx}, \quad x \to -\infty, \quad \varkappa_0 \coloneq \lim_{Z \to 0} \rho(Z)^{1/2} = (-t)^{1/2}.
\end{equation}
Thus, a ratio formed directly from coefficients on opposite sides would contain $\varkappa_\infty/\varkappa_0 = \rho(\infty) = -t^{-1}$. The physical exchange condition identifies the $x<0$ wave with a wave in the $x>0$ particle ordering by multiplying it by $\rho(\infty)$. Because $\rho(\infty) \varkappa_0 = \varkappa_\infty$, this identification gives the same normalization on both sides. Consequently, in the fixed-ordering convention used here, the factor $\rho(Z)^{1/2}$ contributes no additional scattering phase.

We have therefore shown that the scattering for the physical Hamiltonians $H_{t,q}^\textup{spin}$ reduces to the scattering of the hyperbolic spinless Ruijsenaars--Schneider model in the $t$-symmetric and $t$-antisymmetric sectors with effective coupling constants $t$ and $qt$, respectively. Let $S_{t,q}^0(u)$ denote the scattering phase of the hyperbolic spinless Ruijsenaars--Schneider model. We again use the parametrization
\begin{equation}\label{log_parameters}
    q = e^{-2\pi\I\hbar}, \qquad t^{1/2} = e^{-\pi\I\gamma}, \qquad u = e^{2\pi\theta},
\end{equation}
where $0 < \hbar < 1$ and $0 < \gamma < 1+\hbar$, as well as $\theta = \frac{\hbar k}{\pi}$. Recall that the eigenproblem depends on the logarithmic lifts $\hbar$ and $\gamma$ through the modular-dual Hamiltonians. Therefore, the scattering phase also depends on $\hbar$ and $\gamma$, even though the physical Hamiltonian $H_{t,q}^\textup{spin}$ does not. Here and below, we use the notation $S_{t,q}^0(u)$, understanding that this scattering phase depends on the logarithmic lifts \eqref{log_parameters}. According to \cite{ruijsenaarsFirstOrderAnalytic1997,arutyunovElementsClassicalQuantum2019}, the scattering phase may be explicitly given by
\begin{equation}\label{eq:S0product}
    S_{t,q}^0(u) = -\prod_{j=1}^\infty \frac{\mathsf{g}_j(\theta)}{\mathsf{g}_j(-\theta)}, \qquad
    \mathsf{g}_j(\theta) \coloneq \frac{\Gamma(-\I\frac{\theta}{\hbar} + \frac{j}{\hbar}-\frac{\gamma}{\hbar} + 1) \Gamma(-\I\frac{\theta}{\hbar} + \frac{j-1}{\hbar}+\frac{\gamma}{\hbar})}{\Gamma(-\I\frac{\theta}{\hbar} + \frac{j-1}{\hbar} + 1) \Gamma(-\I\frac{\theta}{\hbar} + \frac{j}{\hbar})},
\end{equation}
where $\Gamma(z)$ is the gamma function. It satisfies $|S_{t,q}^0(u)|=1$ and is unitary in the sense that
\begin{equation}\label{pref_unit}
    S_{t,q}^0(u) S_{t,q}^0(u^{-1}) = 1.
\end{equation}

Under the shift of the coupling, the scattering phase furthermore satisfies
\begin{equation}\label{Sqt_versus_St}
    S_{qt,q}^0(u) = \frac{t-u}{tu-1}\, S_{t,q}^0(u).
\end{equation}
In this way, we obtain the full $S$-matrix of the physical Hamiltonians $H_{t,q}^\textup{spin}$:
\begin{equation}\label{Sfull}
    S(u) = S_{t,q}^0(u) \left[ \Pi^+ + \frac{t-u}{tu-1} \Pi^- \right] = S_{t,q}^0(u) \check R(u).
\end{equation}
The braiding unitarity of $S(u)$ follows from \eqref{pref_unit} and the relation $\check R(u)\check R(u^{-1})=\mathbbm{1}$. 
%In appendix \ref{app:joint-scattering}
%we provide an independent derivation of \eqref{Sfull} from the exact two-body wave function
%of the spin model.

\smallskip

We now determine the scalar scattering phase of the physical
modular-dual Hamiltonian introduced in section~\ref{sec:phys_hams}. Its difference
operator has the same spinless Ruijsenaars--Schneider form as the
original one, with the parameters and spectral variable transformed as
\begin{equation}
\moddual{\hspace{-0.4mm}\hbar}=\frac{1}{\hbar},\qquad
\moddual{\hspace{-0.4mm}\gamma}=\frac{\gamma}{\hbar},\qquad
\moddual{\hspace{-0.4mm}\theta}=\frac{\theta}{\hbar},\qquad
 \u=e^{2\pi\hspace{-0.3mm}\moddual{\hspace{-0.4mm}\theta}}=u^{1/\hbar}.
 \label{eq:dual-scattering-parameters}
\end{equation}
The transformation of $\theta$ also follows from the asymptotic
wave number: with $\theta=\frac{\hbar k}{\pi}$, the dual shift has the
corresponding spectral parameter $\moddual{\hspace{-0.4mm}\theta}=\frac{k}{\pi}$.

Applying the spinless scattering formula \eqref{eq:S0product} to these transformed
parameters gives the scalar phase of the dual Hamiltonian,
\begin{equation}
 S^0_{\t,\q}(\u)
 =
 -
 \prod_{j=1}^{\infty}
 \frac{\moddual{\hspace{-0.4mm}{\mathsf g}}_j(\theta)}
      {\moddual{\hspace{-0.4mm}{\mathsf g}}_j(-\theta)},
 \quad
 \moddual{\hspace{-0.4mm}{\mathsf g}}_j(\theta)
 =
 \frac{
 \Gamma(-\I\theta+j\hbar-\gamma+1)\,
 \Gamma(-\I\theta+(j-1)\hbar+\gamma)
 }{
 \Gamma(-\I\theta+(j-1)\hbar+1)\,
 \Gamma(-\I\theta+j\hbar)
 }.
 \label{eq:phase-dual-product}
\end{equation}
Here $\moddual{\hspace{-0.4mm}{\mathsf g}}_j(\theta)$ is precisely the
factor ${\mathsf g}_j$ of \eqref{eq:S0product} evaluated at
$(\moddual{\hspace{-0.4mm}\hbar},\moddual{\hspace{-0.4mm}\gamma},\moddual{\hspace{-0.4mm}\theta})$.

Remarkably, the change of difference scale does not change the normalized scattering phase. The period-exchange identity for the hyperbolic scattering function found by Ruijsenaars \cite{ruijsenaarsFirstOrderAnalytic1997} equates the two convergent ratios of gamma products, yielding
\begin{equation}
 S^0_{\t,\q}(\u)
 =
 S^0_{t,q}(u).
 \label{eq:modular-dual-scattering-equality}
\end{equation}
Thus the physical Hamiltonian $H^{\mathrm{spin}}_{t,q}$ and its commuting modular-dual Hamiltonian have the same scalar scattering factor, despite their different dispersion relations. In particular, the factor $S^0_{t,q}(u)$ in the spin scattering matrix \eqref{Sfull} is also the scalar phase of the modular-dual Hamiltonians. 
%The identity concerns
%the normalized ratios in \eqref{eq:S0product} and
%\eqref{eq:phase-dual-product}; it does not assert convergence or
%equality of the products of numerator gamma factors separately.

The equality of scalar phases in  \eqref{eq:modular-dual-scattering-equality} does not, by itself, determine
the spin dependence of dual scattering: the modular-dual Hamiltonian
acts trivially on the spin space, and its shifts leave \(Z=e^{2\pi x}\)
unchanged.  The relevant scattering states are instead selected by
requiring them to be simultaneous eigenfunctions of the dual
Hamiltonian and \(H^{\mathrm{spin}}_{t,q}\), subject to the physical
exchange condition.  In Appendix~\ref{app:joint-scattering} we
give these states in the two sectors from the
Hallnäs--Ruijsenaars joint eigenfunctions \cite{hallnasJointEigenfunctionsRelativistic2012}.  The symmetric channel
uses the scalar coupling \(t\), while the antisymmetric channel uses
\(qt\); both correspond to the same dual physical Hamiltonian.  Their
outgoing-to-incoming amplitude ratios then reproduce the two
eigenvalues of \eqref{Sfull}.  Thus \(S(u)\) is the scattering matrix for
both Hamiltonians on this common physical state space, despite
their different dispersion relations.

\section{Comparison with affine Toda field theory}\label{sec:comparison}

Affine Toda field theory of type $A_{\ell-1}^{(1)}$ is the integrable 1+1d field theory defined by the Lagrangian density
\begin{equation}
    \mathcal{L} = \frac{1}{2} \sum_{\alpha \in \Z_\ell} (\partial_\mu \phi^\alpha) (\partial^\mu \phi^\alpha) + \frac{m^2}{\beta^2} \sum_{\alpha \in \Z_\ell} e^{\I\beta(\phi^\alpha-\phi^{\alpha+1})}, \qquad 
     \sum_{\alpha \in \Z_\ell}\phi^{\alpha}=0\, .
\end{equation}
The coupling $\beta$ may be reparametrized as $\lambda = \frac{4\pi}{\beta^2}-1$. The sine-Gordon model corresponds to the case $\ell=2$.

The $S$-matrices of real and imaginary coupling $A_{\ell-1}^{(1)}$ affine Toda field theory have been studied extensively \cite{bradenAffineTodaField1990,bradenMultiplePolesOther1991,christeIntegrableSystemsAway1990,christeElasticSmatrices11990,doreyRootSystemsPurely1992,hollowoodQuantizingSLNSolitons1993,gandenbergerExactSmatricesBound1995,gandenbergerTrigonometricSMatricesAffine1998}. The solitons of $A_{\ell-1}^{(1)}$ affine Toda field theory come in $\ell-1$ species, which we index by $a$ and $b$, corresponding to the $\ell-1$ fundamental representations $\Lambda^k \C^\ell$ of $\mathfrak{sl}_\ell$. In the homogeneous gradation, Gandenberger gives the formula \cite{gandenbergerTrigonometricSMatricesAffine1998}
\begin{equation}\label{Sab}
    S_{a,b}(\vartheta) = F_{a,b}(\mu) k_{a,b}(\mu) \check R_{a,b}(x_\mathrm{T}),
\end{equation}
where $\mu = -\frac{\I \ell \lambda \vartheta}{2\pi}$ and $x_\mathrm{T} = e^{\ell\lambda\vartheta}$ for $\vartheta=\vartheta_1-\vartheta_2$ being the difference of the two incoming soliton rapidities. In the case $a=b=1$, we have $k_{1,1}(\mu) = 1$ and
\begin{equation}\label{F11}
    F_{1,1}(\mu) = -\prod_{j=1}^\infty \frac{g_j(\mu)}{g_j(-\mu)}, \qquad g_j(\mu) \coloneq \frac{\Gamma(\mu+(j-1)\ell \lambda + \lambda+1) \Gamma(\mu + j\ell \lambda - \lambda)}{\Gamma(\mu + (j-1)\ell\lambda + 1) \Gamma(\mu + j\ell\lambda)}.
\end{equation}
We conclude our short exposition of the affine Toda theory
results by recalling the dispersion relation for two fundamental
solitons of equal mass. Normalizing this mass to one and writing
\(\vartheta=\vartheta_1-\vartheta_2\) as above, their rapidities
in the center-of-mass frame are
\(\vartheta_1=\vartheta/2\) and
\(\vartheta_2=-\vartheta/2\). Since each soliton has energy
\(E_j=\cosh\vartheta_j\), the total energy is
\begin{equation}\label{Toda_dispersion}
E_{\mathrm T}(\vartheta)=2\cosh\frac{\vartheta}{2}\, .
\end{equation}

An earlier correspondence in the spinless case motivates our comparison of the scattering matrix \eqref{Sfull} with fundamental soliton matrix $S_{1,1}(\vartheta)$ in \eqref{Sab}. The hyperbolic Ruijsenaars--Schneider system was introduced in connection with sine-Gordon solitons: at a distinguished value of its coupling, its classical scattering reproduces their factorized time delays \cite{ruijsenaarsNewClassIntegrable1986,ruijsenaarsReflectionlessAnalyticDifference2001}. At the quantum level, Ruijsenaars showed that the two-body spinless scattering phase, with the same identification of couplings, reproduces the sine-Gordon soliton--soliton amplitude \cite{ruijsenaarsReflectionlessAnalyticDifference2001}; see also the explicit comparison in \cite{bajnokComparingEllipticRuijsenaars2026}. 

Let us identify the sector of the hyperbolic spin Ruijsenaars--Schneider model that reproduces this result. For $\ell=2$, the states of two solitons of the same topological charge, $|{++}\rangle$ and $|{--}\rangle$, belong to the $t$-symmetric spin subspace. Since $\check R(u)$ acts as the identity on this subspace, their amplitude in our model is $S^0_{t,q}(u)$, as follows from \eqref{Sfull}. The $t$-antisymmetric sector contributes instead to the neutral soliton--antisoliton sector. 
%Antisymmetry of a coordinate wavefunction
%in a spinless scattering construction does not refer to this
%$t$-antisymmetric spin subspace.

We now compare the scalar factors $\mathsf g_j(\theta)$ and $g_{j}(\mu)$ in \eqref{eq:S0product} and \eqref{F11}, respectively. They agree upon setting
\begin{equation}\label{param_identif_1}
  \mu=-\frac{\I\theta}{\hbar},\qquad
  \ell\lambda=\frac{1}{\hbar},\qquad
  \lambda=\frac{\gamma}{\hbar}-1.
\end{equation}
The first identification, together with the definition of $\mu$
below \eqref{Sab}, gives $\vartheta=2\pi\theta$. The remaining two imply
\begin{equation}
  \ell(\gamma-\hbar)=1,
  \qquad
  tq^{-1}=e^{-2\pi \I/\ell}.
\end{equation}
With these identifications, the scalar amplitudes satisfy
\begin{equation}\label{match_scalar_factor}
  F_{1,1}(\mu)=S^0_{t,q}(u).
\end{equation}
For $\ell=2$, this recovers the spinless
Ruijsenaars--Schneider/sine-Gordon correspondence in the
$t$-symmetric sector: $\lambda=1/(2\hbar)$,
$\gamma=\hbar+\tfrac12$, and $t=-q$. The dispersion relations agree under the same identification of
rapidities. Indeed, $\vartheta=2\pi\theta$ gives $E(\theta)=E_{\mathrm T}(\vartheta)$, where the soliton mass is normalized to one, as in \eqref{Toda_dispersion}.

\medskip
However, the agreement of the scalar factors in \eqref{match_scalar_factor} does not extend to the matrix parts of the two scattering amplitudes. This can already be seen for $\ell=2$. In the homogeneous gradation, Gandenberger's fundamental matrix has eigenvalue $1$ in the $t$-symmetric sector and
eigenvalue
\begin{equation}
 \rho_{\mathrm T}(\vartheta)
 =\frac{1-x_\mathrm{T} \mathsf q_{\mathrm T}^{\,2}}{x_\mathrm{T} -\mathsf q_{\mathrm T}^{\,2}},
 \qquad
 x_\mathrm{T} = e^{2\lambda\vartheta},
 \qquad
 \mathsf q_{\mathrm T}=e^{\I\pi\lambda},
\end{equation}
in the $t$-antisymmetric sector. Under the scalar-factor identification \eqref{param_identif_1},
$\lambda=1/(2\hbar)$, this becomes
\begin{equation}
 \rho_{\mathrm T}(\vartheta)
 =\frac{1-e^{(\vartheta+\I\pi)/\hbar}}
        {e^{\vartheta/\hbar}-e^{\I \pi/\hbar}}
 =-\frac{\sinh\!\left((\vartheta+\I\pi)/(2\hbar)\right)}
         {\sinh\!\left((\vartheta-\I \pi)/(2\hbar)\right)}.
\end{equation}
By contrast, the eigenvalue of our matrix $\check R(u)$ in the $t$-antisymmetric channel is, using $\gamma=\hbar+\tfrac12$ and $u=e^{2\pi\theta} = e^{\vartheta}$,
\begin{equation}
 \rho(\vartheta)
 =\frac{t-u}{tu-1}
 =\frac{\cosh(\vartheta/2+\I\pi\hbar)}
        {\cosh(\vartheta/2-\I\pi\hbar)}.
\end{equation}
These functions are generally not equal. Thus \eqref{param_identif_1} establishes the correspondence in the $t$-symmetric sector for $\ell=2$, but the same parameter identification does not identify the full fundamental scattering matrices.  

\smallskip

Remarkably, the mismatch found above is specific to the identification \eqref{param_identif_1}: the modular-dual representation \eqref{eq:phase-dual-product} reveals a second parameter identification under which the full $S$-matrices agree, including their matrix parts. Comparing $\moddual{\hspace{-0.4mm}{\mathsf g}}_j(\theta)$ in \eqref{eq:phase-dual-product} with $g_j(\mu)$ in \eqref{F11}, we set
\begin{equation}
 \mu=-\I\theta,\qquad
 \ell\lambda=\hbar,\qquad
 \lambda=\gamma-1.
 \label{eq:toda-dual-identification}
\end{equation}
The two gamma functions in the numerator then agree, in the opposite order,
and the denominator gamma functions agree directly. Since
$\mu=-\I\ell\lambda\vartheta/(2\pi)$, this identification gives
\begin{equation}
 \vartheta=\frac{2\pi\theta}{\hbar},\qquad
 x_\mathrm{T} = e^{\ell\lambda\vartheta}=e^{2\pi\theta}=u.
 \label{eq:toda-dual-rapidity}
\end{equation}
It follows from \eqref{eq:phase-dual-product} that
$F_{1,1}(\mu)=S^0_{t,q}(u)$.

The same identification matches the eigenvalues of the fundamental
braided matrices. Indeed, writing
$\mathsf q_{\mathrm T}=e^{\I\pi\lambda}$ for Gandenberger's quantum-group
parameter, we obtain
\[
 \mathsf q_{\mathrm T}^{\,2}
 =e^{2\pi \I(\gamma-1)}
 =t^{-1}.
\]
The eigenvalue in the symmetric channel is $1$ in both models,
whereas in the antisymmetric channel Gandenberger's eigenvalue
becomes
\begin{equation}
 \frac{1-x_\mathrm{T} \mathsf q_{\mathrm T}^{\,2}}{x_\mathrm{T} -\mathsf q_{\mathrm T}^{\,2}}
 =\frac{1-u/t}{u-1/t}
 =\frac{t-u}{tu-1}.
 \label{eq:toda-dual-matrix}
\end{equation}
This is precisely the eigenvalue of $\check R(u)$ in \eqref{Sfull}.
Thus, in the common homogeneous gradation and with the fundamental
spin spaces identified, both the scalar and matrix parts agree, yielding
\begin{equation}
 S_{1,1}(\vartheta)=S(u).
 \label{eq:toda-full-match}
\end{equation}
The locus where this agreement happens is
\begin{equation}
 \gamma=1+\frac{\hbar}{\ell},
 \qquad t^\ell=q.
 \label{eq:toda-full-locus}
\end{equation}
Unlike the identification \eqref{param_identif_1}, this one establishes agreement of the full $S$-matrices.

Agreement of scattering matrices does not by itself identify their dispersion relations. With the rapidity relation \eqref{eq:toda-dual-rapidity}, the affine Toda dispersion relation \eqref{Toda_dispersion} reads
\begin{equation}
 E_\mathrm{T}(\vartheta)
 =2\cosh\!\left(\frac{\pi\theta}{\hbar}\right),
\end{equation}
whereas the physical Hamiltonian \eqref{H_spin} has $E(\theta)=2\cosh(\pi\theta)$. The Toda dispersion relation instead agrees with that of the measure-conjugated first modular-dual Hamiltonian introduced in section \ref{sec:phys_hams}. Its two-body shifts change $x$ in $Z = e^{2\pi x}$ by $\pm \I$; hence its asymptotic action on $e^{\I kx}$ has eigenvalue
\begin{equation}
\moddual{\hspace{-0.8mm}E}(k)
 =2\cosh(k)
 =2\cosh\!\left(\frac{\pi\theta}{\hbar}\right)
 =E_\mathrm{T}(\vartheta),
 \qquad \theta=\frac{\hbar k}{\pi}.
 \label{eq:toda-dual-dispersion}
\end{equation}

%The lift $\gamma=1+\hbar/\ell$ lies outside the fundamental range $0<\gamma<(1+\hbar)/2$ chosen after \eqref{log_lift}.  The full matrix comparison uses the gamma-product representation continued to the specified lift. 
%The reflection \(\gamma\mapsto1+\hbar-\gamma\) leaves the scalar
%scattering phase invariant, but sends \(t\) to \(q/t\). It
%therefore changes the antisymmetric eigenvalue
%\((t-u)/(tu-1)\) for generic \(u\); the full-matrix
%identification requires the specified logarithmic lift.
%\todomargin{We should think about this more}

\smallskip

Together, \eqref{eq:toda-full-match} and \eqref{eq:toda-dual-dispersion} give a physical interpretation of the matching. On the locus $t^\ell=q$, the joint two-particle scattering states constructed in Appendix~\ref{app:joint-scattering} have, under evolution by the physically normalized modular-dual Hamiltonian, the same dispersion relation as a pair of fundamental affine Toda solitons. Their incoming-to-outgoing spin amplitudes also agree with the fundamental soliton $S$-matrix, after the identification of spin spaces and rapidities in \eqref{eq:toda-dual-rapidity}. Thus the modular-dual evolution reproduces the two-body scattering data of these solitons and, where a wave-packet interpretation applies, the time delays obtained from derivatives of the scattering eigenphases with respect to energy.

\smallskip

We conclude this section with the following observation. The affine Toda identification \(t^\ell=q\) can be
combined with the condition \(t=q^{-1}\) of the reduced model.
Writing \(\lambda=4\pi/\beta^2-1\), their intersection is
specified by
\begin{equation}
  (\ell+1)\lambda=m\in\mathbb Z,
  \qquad
  \frac{\beta^2}{4\pi}
    =\frac{\ell+1}{\ell+1+m}.
\end{equation}
On the logarithmic lift used in the scattering comparison,
\eqref{eq:toda-dual-identification} and \eqref{eq:toda-full-locus} give
\(\hbar=\ell\lambda=\ell m/(\ell+1)\).
For \(\ell\geq2\), the condition \(0<\hbar<1\) imposed in
\eqref{log_parameters} therefore selects \(m=1\). Other integers in the
coupling condition require a different logarithmic lift and
are not considered here. The selected parameters are
\begin{equation}
  \hbar=\frac{\ell}{\ell+1},
  \qquad
  \gamma=\frac{\ell+2}{\ell+1},
  \qquad
  t=e^{-2\pi \I/(\ell+1)}=q^{-1}.
  \label{eq:parafermion-overlap-parameters}
\end{equation}
In particular, \(t^{\ell+1}=1\). %We retain the displayed, unreflected value of \(\gamma\) throughout.

These parameters lie precisely on a locus where
the spinless hyperbolic Ruijsenaars--Schneider scattering phase becomes a finite product. To be concrete, in the variables of \eqref{eq:S0product}, the truncation condition for the product is
\(\gamma=(M+1)\hbar-S\), where \(M\geq1\) and \(S\geq0\)
are integers. Here it holds with
\[
  M=\ell-1,\qquad S=\ell-2,
  \qquad
  \gamma=\ell\hbar-(\ell-2).
\]
Let \(u=e^{2\pi\theta}=e^{\hbar\vartheta}\), with
\(\vartheta=2\pi\theta/\hbar\). Including the normalization
of \eqref{pref_unit}, the finite product is
\begin{align}
 S^0_{t,q}(u)
 &=
 \prod_{m=1}^{\ell-1}
 \frac{\sinh(
       \frac{\hbar\vartheta}{2}
       -\frac{\I\pi m}{\ell+1})}
      {\sinh(
       \frac{\hbar\vartheta}{2}
       +\frac{\I\pi m}{\ell+1})}
 \prod_{s=1}^{\ell-2}
 \frac{\sinh(
       \frac{\vartheta}{2}
       +\frac{\I\pi s}{\ell})}
      {\sinh(
       \frac{\vartheta}{2}
       -\frac{\I\pi s}{\ell})}=
 \frac{tu-1}{t-u}\,
 \frac{\sinh(\vartheta/2+\I\pi/\ell)}
      {\sinh(\vartheta/2-\I\pi/\ell)}.
 \label{eq:parafermion-finite-product}
\end{align}
The second equality follows by pairing the indices
\(m\leftrightarrow\ell+1-m\) and
\(s\leftrightarrow\ell-s\) within the finite products and completing each product by its missing final factor.
%For \(\ell=2\), the product over \(s\) is empty.

The scattering phase of the $t$-antisymmetric sector is obtained using
the coupling-shift relation \eqref{Sqt_versus_St}. Its rational factor
cancels the prefactor in
\eqref{eq:parafermion-finite-product}, giving the exact
identity
\begin{equation}
 S^0_{qt,q}(u)
 =\frac{t-u}{tu-1}\,S^0_{t,q}(u)
 =\frac{\sinh(\vartheta/2+\I\pi/\ell)}
        {\sinh(\vartheta/2-\I\pi/\ell)}.
 \label{eq:rs-parafermion-eigenvalue}
\end{equation}

After the standard RSOS restriction, the coupling selected
above is associated with the thermal perturbation of the
first unitary \(W_\ell\) minimal model, equivalently the
\(\mathbb Z_\ell\) parafermion theory \cite{KoberleSwieca1979,Fateev1991ZN,devegaFactorizableSmatricesPerturbed1991,FateevPostnikovPugai2006,takacsNonunitarityQuantumAffine1999}. Its fundamental two-body amplitude is precisely the final factor in \eqref{eq:rs-parafermion-eigenvalue}. Its massive particles are labelled by \(a=1,\ldots,\ell-1\), with sine-law mass ratios
\begin{equation}
  \frac{M_a}{M_1}
    =\frac{\sin(\pi a/\ell)}{\sin(\pi/\ell)}.
  \label{eq:parafermion-mass-ratios}
\end{equation}
These mass ratios should be compared to the mass ratios derived in the fusion analysis of the next section.

For \(\ell=3\), the selected coupling is
\begin{equation}
  \frac{\beta^2}{4\pi}=\frac45.
\end{equation}
In this case \(\hbar=3/4\), \(\gamma=5/4\), \(t=-\I\),
\(q=\I\), and \(u=e^{3\vartheta/4}\).
Equation \eqref{eq:rs-parafermion-eigenvalue} becomes the
fundamental scattering amplitude of the thermally perturbed
three-state Potts model.

\section{The fusion bootstrap}
\label{sec:fusion}

We now consider the fusion of the two-body scattering matrix \(S(u)=S^0_{t,q}(u)\check R(u)\) in \eqref{Sfull}, initially with \(q\) and \(t\) independent. This is an \emph{algebraic} bootstrap construction, meaning we assume factorized many-body scattering and use the $t$-antisymmetric sector as a candidate fusion sector. The construction does not by itself establish the existence of bound-state eigenfunctions of \(H^\textup{spin}_{t,q}\).
\smallskip

The eigenvalue of \(\check R(u)\) on the $t$-antisymmetric subspace has a pole at \(u=t^{-1}\), whose residue is proportional to the projector \(\Pi^-\) onto \(\bigwedge_t^2 \mathbb C^\ell\). Its interpretation requires the scalar factor on the chosen logarithmic lift. In the notation \eqref{log_parameters}, the matrix pole occurs, among other points, at \(\theta=\I\gamma\) and \(\theta=\I(\gamma-1)\). The cancellation of this matrix pole must be assessed on the
logarithmic lift used for the Toda comparison. On the locus
\(\gamma=1+\hbar/\ell\), its two representatives are
\(\theta=i\gamma\) and
\(\theta=i(\gamma-1)=i\hbar/\ell\). The scalar factor
\(S^0_{t,q}\) has a zero at the first representative. At the
second, the relevant gamma-function argument in
\(g_1(-\theta)\) of \eqref{eq:S0product} is \(1-2/\ell\). For \(\ell=2\)
this produces another zero of \(S^0_{t,q}\), canceling the
matrix pole. For \(\ell\geq3\), \(S^0_{t,q}\) is finite and
nonzero there for generic \(\hbar\), so this matrix pole
survives. The resulting candidate elementary fusion point
for \(\ell\geq3\) is therefore

\begin{equation}
  u=t^{-1},\qquad \theta=\I(\gamma-1).
  \label{eq:fusion-point}
\end{equation}
On the Toda matching lift $\gamma=1+\hbar/\ell$, equation \eqref{eq:toda-dual-rapidity}
maps this point to
\(
    \vartheta_{\mathrm{fus}}
       =\frac{2\pi \I}{\ell}.
\)
For $\ell \geq 3$ it lies in the Toda physical strip $0<\operatorname{Im}\vartheta<\pi$.
Its interpretation as a bound-state pole of the spin Ruijsenaars--Schneider model requires a wavefunction that is normalizable in the relative coordinate, obeys the braided physical-state condition, and is a simultaneous eigenfunction of \(H^{\mathrm{spin}}_{t,q}\) and its modular-dual Hamiltonian.

%Its use as a physical fusion point therefore relies on continuation to the Toda logarithmic lift. A pole in the physical strip remains only a candidate bound state pole until its residue and the corresponding normalizable state have been established. \todomargin{what does it mean to establish the residue?}
\smallskip

Let \(\Pi_a^-\) denote the Hecke antisymmetrizer on \(a\) copies of $\C^\ell$, and put \(V_a=\Pi_a^-(\mathbb C^\ell)^{\otimes a} = \bigwedge_t^a\mathbb C^\ell\), for \(1\leq a\leq\ell-1\). Adjacent copies of $\C^\ell$ in a species-\(a\) state are placed at the fusion ratio \(t^{-1}\). With \(U\) the multiplicative center of the string, their spectral parameters are
\begin{equation}
  z_i=U\,q_\mathrm{T}^{2i-a-1},\qquad i=1,\ldots,a,
  \qquad \frac{z_{i+1}}{z_i}=t^{-1}.
  \label{eq:fusion-string}
\end{equation}
For a second string \(w_j=Vt^{(b+1)/2-j}\), set \(u=U/V\). Factorization then gives the scalar contribution
\begin{equation}
  F^{(t,q)}_{a,b}(u)
  =\prod_{i=1}^{a}\prod_{j=1}^{b}
    S^0_{t,q}(
      u t^{(a-b)/2-i+j}).
  \label{eq:fused-scalar}
\end{equation}
Each factor in this expression is continued on the logarithmic lift specified by the constituent string and the fusion point \eqref{eq:fusion-point}.

It is useful to specify the tensor ordering of the matrix contribution explicitly. A fundamental braided matrix \(\check R\) exchanges its two tensor factors. Acting on
\(V_a\otimes V_b\) from right to left, define
\begin{equation}
  Q_j(u)=
  \check R_{j,j+1}(z_1/w_j)
  \check R_{j+1,j+2}(z_2/w_j)
  \cdots
  \check R_{j+a-1,j+a}(z_a/w_j),
  \qquad j=1,\ldots,b .
  \label{eq:fusion-block}
\end{equation}
The operator \(Q_1\) moves \(w_1\) across the first string and subsequent blocks move \(w_2,\ldots,w_b\) across it. Projecting on both the incoming and outgoing string spaces gives
\begin{equation}
  \mathcal B_{a,b}(u)=
  (\Pi^-_b \otimes \Pi^-_a)
  Q_b(u)\cdots Q_1(u)
  (\Pi^-_a \otimes \Pi^-_b)
  \big|_{V_a\otimes V_b}
  :V_a\otimes V_b\longrightarrow V_b\otimes V_a .
  \label{eq:fused-braid}
\end{equation}
Initially the blocks have lengths \(a,b\); after the braided exchange they have lengths \(b,a\). For example,
\begin{equation}
  \mathcal B_{2,1}(u)=
  \Pi^-_{23}\,
  \check R_{12}(ut^{1/2})
  \check R_{23}(ut^{-1/2})
  \Pi^-_{12}\big|_{V_2\otimes V_1}.
\end{equation}
The candidate fused scattering
matrix is
\begin{equation}
  S^\textup{fus}_{a,b}(u)
  =F^{(t,q)}_{a,b}(u) \,\mathcal B_{a,b}(u).
  \label{eq:fused-scattering}
\end{equation}

We now specialize to the Toda locus using precisely the parameter and spectral-variable identifications of section~\ref{sec:comparison}, under which the fundamental amplitudes agree as in \eqref{eq:toda-full-match}. For the constituent matrix factors we choose the square root \(t^{1/2} = -q_{\rm T}^{-1}\), where \(q_{\rm T}=e^{\I\pi\lambda}\) is Gandenberger's quantum group parameter. What remains to check beyond \eqref{eq:toda-full-match} is the ordering of the constituent matrices, the identification of the incoming and outgoing spin spaces, and the normalization produced by their fusion.

With the constituent ordering in \eqref{eq:fusion-block}, the
arguments and the exchanged tensor factors agree with
Gandenberger's fusion product. In his normalization the rational
factor is, for \(a\geq b\),
\begin{equation}
  k^{\rm T}_{a,b}(u)
   =(-1)^a\prod_{r=1}^{b}
       \frac{1-uq_{\rm T}^{\,a+b-2r}}
            {u-q_{\rm T}^{\,a+b-2r}} .
  \label{eq:fusion-k}
\end{equation}
This factor compares the fusion-preserving matrix product with the
matrix normalized to have unit coefficient in its highest-weight
channel. The comparison uses the channel intertwiners induced by the ordered fusion product 
\eqref{eq:fused-braid}.

Finally, \eqref{eq:fused-scalar}, with the Toda logarithmic lifts,
becomes
\begin{equation}
  F_{a,b}(u)
  =\prod_{i=1}^{a}\prod_{j=1}^{b}
   F_{1,1}\!\left(
      \mu+\frac{\lambda}{2}
        (a+b-2i-2j+2)\right),
  \label{eq:fusion-toda-scalar}
\end{equation}
which is Gandenberger's scalar fusion formula. 

Together with the ordered matrix product \eqref{eq:fused-braid} and its normalization \eqref{eq:fusion-k}, equation \eqref{eq:fusion-toda-scalar} reproduces Gandenberger's higher-species soliton matrices in the same gradation and on the same logarithmic lifts. On the Toda locus, the constituent rapidities corresponding to the string \eqref{eq:fusion-string} are
\begin{equation}
    \vartheta_{a,j}
      =\vartheta_a+\frac{\I \pi}{\ell}(2j-a-1),
      \qquad j=1,\ldots,a.
\end{equation}
The agreement of the fundamental scattering matrix and the modular-dual dispersion relation then suggests a corresponding energy for a fused species. If the strings define normalizable joint eigenstates and their modular-dual energy is additive in the asymptotic constituents, one obtains
\begin{equation}
    E_a(\vartheta_a)
      =\sum_{j=1}^{a}\cosh\vartheta_{a,j}
      =\frac{\sin(\pi a/\ell)}{\sin(\pi/\ell)}
         \cosh\vartheta_a.
\end{equation}
The coefficient is the affine Toda soliton mass ratio, with the fundamental mass normalized to one. Establishing these states and their spectrum, as well as factorized scattering for the physical Hamiltonians, requires a separate analysis left to future work.

\section{Conclusion}

This paper has made four contributions. First, we constructed a reduced realization of the quantum hyperbolic spin Ruijsenaars--Schneider model. Its state space is
\begin{equation}
    \mathcal H_{\mathrm{red}}
    =\mathbb C[X^{\pm1}]\otimes(\mathbb C^\ell)^{\otimes N},
\end{equation}
whose elements are spin-valued wavefunctions. The generalized Macdonald operators arising from the quantized $K$-theoretic Coulomb branch descend to this space when $t=q^{-1}$.

Second, we related the reduced model to the spin Macdonald construction in the two-particle center-of-mass frame. For $\ell=1,2,3,4$, direct calculation shows that the lowest difference operators are related by the factorizing twist of Maillet and Sanchez de Santos, up to scalar factors. This connects two realizations whose physical states obey different particle exchange conditions.

Third, we determined the two-particle scattering matrix of the spin Hamiltonian obtained by conjugating the spin Macdonald operator with the square root of the Ruijsenaars--Macdonald measure. This analysis was carried out for generic, independent parameters $t$ and $q$ in the hyperbolic regime $|t|=|q|=1$, using the algebraically continued coefficients of the conjugated difference operator. The scattering problem separates into two spin sectors: the $t$-symmetric sector is governed by the spinless hyperbolic Ruijsenaars--Schneider model at coupling $t$, while the $t$-antisymmetric sector is related by a scalar conjugation to the spinless model at coupling $qt$. After imposing the physical exchange condition and comparing asymptotic amplitudes in a fixed particle ordering region, we obtain
\begin{equation}
    S(u)=S^0_{t,q}(u)\check R(u),
\end{equation}
where $S^0_{t,q}(u)$ is the spinless scattering phase.

Fourth, we compared the two-particle scattering problem with
fundamental soliton scattering in $A_{\ell-1}^{(1)}$ affine Toda field
theory. On the locus $t^\ell=q$, and with the logarithmic lift and
rapidity identification specified in section~\ref{sec:comparison}, the full scattering
matrices agree. The original spin Hamiltonian generally has a
different energy--rapidity relation. By contrast, the physically
normalized modular-dual Hamiltonian has the Toda two-soliton energy.
The joint physical eigenfunctions constructed in Appendix~A show
that both commuting Hamiltonians have the same incoming-to-outgoing
spin amplitudes on this scattering space. Thus evolution by the
modular-dual Hamiltonian reproduces both the energy and the
scattering matrix of a pair of fundamental Toda solitons. The dual
operator acts trivially on spin variables by itself; its matrix
scattering interpretation depends on the joint eigenfunction and
physical exchange conditions.

Assuming factorized many-body scattering, we also constructed
candidate fused amplitudes for independent $t$ and $q$. On the Toda
locus, their scalar factors and ordered matrix products reproduce
the higher-soliton scattering matrices. The constituent rapidities
then suggest the Toda mass ratios for bound states of the
modular-dual dynamics. Establishing such states in the spin
Ruijsenaars--Schneider model remains an open problem: one must
construct normalizable joint eigenfunctions, determine their
spectrum and pole residues, and establish factorization beyond two
particles. 
%The agreement found here concerns on-shell scattering
%data and does not establish an equivalence with the full Toda fieldt heory. 
Finally, the reduction of the Coulomb-branch model was
constructed at $t=q^{-1}$; its intersection with the Toda locus is
the special root-of-unity setting discussed at the end of
section~\ref{sec:comparison}.

It also remains to establish the correspondence between the reduced Coulomb-branch model and the spin Macdonald construction for arbitrary $\ell$ and $N$, including their higher commuting Hamiltonians. The horizontal quantum loop algebra, which is a symmetry of the Coulomb branch construction, may be central to such a proof. In particular, one should determine whether its action descends to the reduced space and can be used to construct an intertwiner between the two realizations.

The trigonometric spin Ruijsenaars--Schneider model presents a separate problem. Its representation theory and physical state spaces deserve a systematic investigation, as does its Hermitian structure. Schur quantization may provide a suitable framework for the latter question~\cite{gaiottoSchurQuantizationComplex2024}. An analysis of operator domains and self-adjoint realizations would complement the formal adjointness properties considered here.

Finally, an independent direction is to establish a relationship between the elliptic spin Ruijsenaars--Schneider models obtained from Coulomb branches and from elliptic spin Macdonald constructions. In particular, one may ask whether an elliptic analogue of the factorizing twist relates their exchange operators and commuting Hamiltonians, and how dynamical inhomogeneities enter that correspondence.

\acknowledgments

We thank Rob Klabbers, Jules Lamers, Davide Polvara, Didina Serban, and Jörg Teschner for valuable discussions and comments. G.A. acknowledges support by the DFG under Germany's Excellence Strategy -- EXC 2121 ``Quantum Universe'' -- 390833306. G.A. and L.H. acknowledge support by the DFG -- SFB 1624 -- ``Higher structures, moduli spaces and integrability'' -- 506632645. H.B. acknowledges Armenian HESC grant 21AG-1C024 for financial support.

%\paragraph{Competing interests.} The %authors have no relevant financial or %non-financial interests to disclose.

%\paragraph{Data availability.} The %authors declare that the data %supporting the findings of this study %are available within the paper.

\appendix 
\def\a{\mathfrak{a}}
\def\b{\mathfrak{b}}
\def\d{\mathfrak{d}}

\section{Joint scattering eigenfunctions}\label{app:joint-scattering}

We can make the relation between the two scattering problems more precise in the two-particle case. Use the parameters of the hyperbolic joint eigenfunctions of \cite{hallnasJointEigenfunctionsRelativistic2017},
\begin{equation}
  \a_+ = 1,\qquad \a_- = \hbar,\qquad \b = \gamma,
  \qquad Z = e^{2\pi x}.
\end{equation}
Let \(\varPhi_{\b}(x;k)\) be its center-of-mass-reduced, physically
normalized two-body eigenfunction, with incoming coefficient
normalized to one.  It simultaneously satisfies
\begin{equation}
H_{t,q}\varPhi_{\b}=2\cosh(\hbar k)\varPhi_{\b},
  \qquad  \moddual{\hspace{-0.8mm}H}_{\t,\q}
  \varPhi_{\b}
       =2\cosh(k)\varPhi_{\b}.
\end{equation}
It is even in \(x\), and its fixed-ordering asymptotics are
\begin{equation}\label{known_asymptotics}
  \varPhi_{\b}(x;k)\sim e^{-\I kx}
       +S^0_{t,q}(u)e^{\I kx},
  \qquad x\rightarrow+\infty .
\end{equation}

To derive the scattering amplitudes from the wave functions, we use
the Halln\"as--Ruijsenaars integral representation. We first fix the
hyperbolic-gamma conventions entering its kernel. Let \(G\) denote
the hyperbolic gamma function with periods \(\a_+\) and \(\a_-\), and set
\begin{equation}
  \a=\frac{\a_++\a_-}{2},\qquad
  c_{\b}(x)=\frac{G(x+\I \a-\I \b)}{G(x+\I \a)},\qquad
  w_{\b}(x)=\frac{1}{c_{\b}(x)c_{\b}(-x)}.
\end{equation}
For clarity, we specify the normalization and properties of \(G\)
used below. For \(|\operatorname{Im}z|<\a\), it is defined by
\begin{equation}
 G(\a_+,\a_-;z)
 =\exp\!\left[
   \mathrm{i}\int_0^\infty\frac{dy}{y}
   \left(
     \frac{\sin(2yz)}
          {2\sinh(\a_+y)\sinh(\a_-y)}
     -\frac{z}{\a_+\a_-y}
   \right)
 \right],
\end{equation}
and extends meromorphically to 
\(z\in\mathbb C\). In particular,
\(G(0)=1\), \(G(-z)=G(z)^{-1}\).
The function $G$ obeys the following 
difference equations
\begin{equation}
 \frac{G(z+\mathrm{i}\a_+/2)}{G(z-\mathrm{i}\a_+/2)}
   =2\cosh\!\left(\frac{\pi z}{\a_-}\right),
 \qquad
 \frac{G(z+\mathrm{i}\a_-/2)}{G(z-\mathrm{i}\a_-/2)}
   =2\cosh\!\left(\frac{\pi z}{\a_+}\right).
   \label{hyper_diff_eqs}
\end{equation}
Its poles and zeros lie, respectively, at
\begin{equation}
 z=-\mathrm{i}\a-\mathrm{i}m\a_+-\mathrm{i}n\a_-,
 \qquad
z=\mathrm{i}\a+\mathrm{i}m\a_++\mathrm{i}n\a_-,
 \qquad m,n\in\mathbb Z_{\geq0}.
\end{equation}
In particular, the pole at \(z=-\mathrm{i}\a\) is simple.

With these conventions, the Halln\"as--Ruijsenaars representation
of the eigenfunction is, up to a \(k\)-dependent overall factor
chosen to make the incoming coefficient equal to one,
\begin{equation}\label{int_rep_wave_function}
  \varPhi_{\b}(x;k)=w_{\b}(x)^{1/2}
    \int_{\mathbb R} dz\,e^{2\I kz}
    \prod_{\epsilon=\pm}
    \frac{G(\epsilon x/2-z-\I \b/2)}
         {G(\epsilon x/2-z+\I \b/2)}.
\end{equation}
On the Toda lift \(\gamma=1+\hbar/\ell<1+\hbar\), the original coupling
\(\b=\gamma\) satisfies \(0<\b<2\a=\a_++\a_-\). Thus the real contour
in \eqref{int_rep_wave_function} gives the symmetric-channel eigenfunction within the
Halln\"as--Ruijsenaars range \cite{hallnasJointEigenfunctionsRelativistic2012}. The antisymmetric channel instead
requires the shifted coupling 
\(\b'=\b+\a_-\), which satisfies 
\(\b'>2\a\)
on this lift. To obtain its eigenfunction, the integral and its
contour must be analytically continued through \(\b=2\a\). To describe
this continuation, write
\begin{equation}
  I_{\b}(z;x,k)
  =e^{2\I kz}\prod_{\epsilon=\pm}
    \frac{G(\epsilon x/2-z-\I \b/2)}
         {G(\epsilon x/2-z+\I \b/2)}.
\end{equation}
For \(x>0\), set
\begin{equation}
x_1=\frac{x}{2},\qquad x_2=-\frac{x}{2}.
\end{equation}
The nearest poles associated with the two factors in the integrand are
\begin{equation}
z_j^{\uparrow}=x_j+\I\left(\a-\frac{\b}{2}\right),
\qquad
z_j^{\downarrow}=x_j-\I\left(\a-\frac{\b}{2}\right),
\qquad j=1,2.
\end{equation}
The poles \(z_j^{\uparrow}\) arise from the numerator, while \(z_j^{\downarrow}\) arise
from zeros of the denominator. For \(\b<2\a\), they lie on opposite
sides of the real contour. On the Toda logarithmic lift
\(\gamma=1+\hbar/\ell\), however,
\begin{equation}
\b'=\b+\a_-=2\a+\delta,\qquad
\delta=\frac{\a_-}{\ell}<\a_-.
\end{equation}
Thus \(z_j^{\uparrow}\) and \(z_j^{\downarrow}\) exchange sides as \(\b\) passes through
\(2\a\). Since \(\delta<\a_-\), no poles farther along either
hyperbolic-gamma pole lattice cross the contour. The pole positions
and the required contour deformation are illustrated in
Figure~\ref{fig:deformation_contour}. We define 
\(C_{\b'}\) by
continuously deforming \(\mathbb R\), keeping each pole on the same
side of the contour as before the crossing.
Equivalently, for
\(x>0\) and generic parameters, this prescription reads
\begin{equation}
\int_{C_{\b'}} I_{\b'}(z;x,k)\,dz
=
\int_{\mathbb R} I_{\b'}(z;x,k)\,dz
+
2\pi \I\sum_{j=1}^{2}
\left(
\underset{z=z_j^{\uparrow}}{\operatorname{Res}}\,
I_{\b'}(z;x,k)
-
\underset{z=z_j^{\downarrow}}{\operatorname{Res}}\,
I_{\b'}(z;x,k)
\right),
\label{eq:continued-contour-residues}
\end{equation}
where the pole positions in the residue terms are evaluated at
\(\b=\b'=2\a+\delta\), so
\begin{equation}
z_j^\uparrow=x_j-\frac{\I \delta}{2},\qquad
z_j^\downarrow=x_j+\frac{\I\delta}{2}, \qquad
x_1=\frac{x}{2}\, \quad x_2=-\frac{x}{2}.
\end{equation}
The square root of \(w_{\b}(x)\) and the normalization of the incoming
wave are continued along the same path. We now calculate the
large-\(x\) asymptotics of the real-axis integral and the residue
terms in \eqref{eq:continued-contour-residues} separately. This gives a wave-function derivation of
the relative scattering phase found in section~\ref{sec:scattering}.

\begin{figure}[t]
    \centering
    \includegraphics[width=1.0\textwidth]{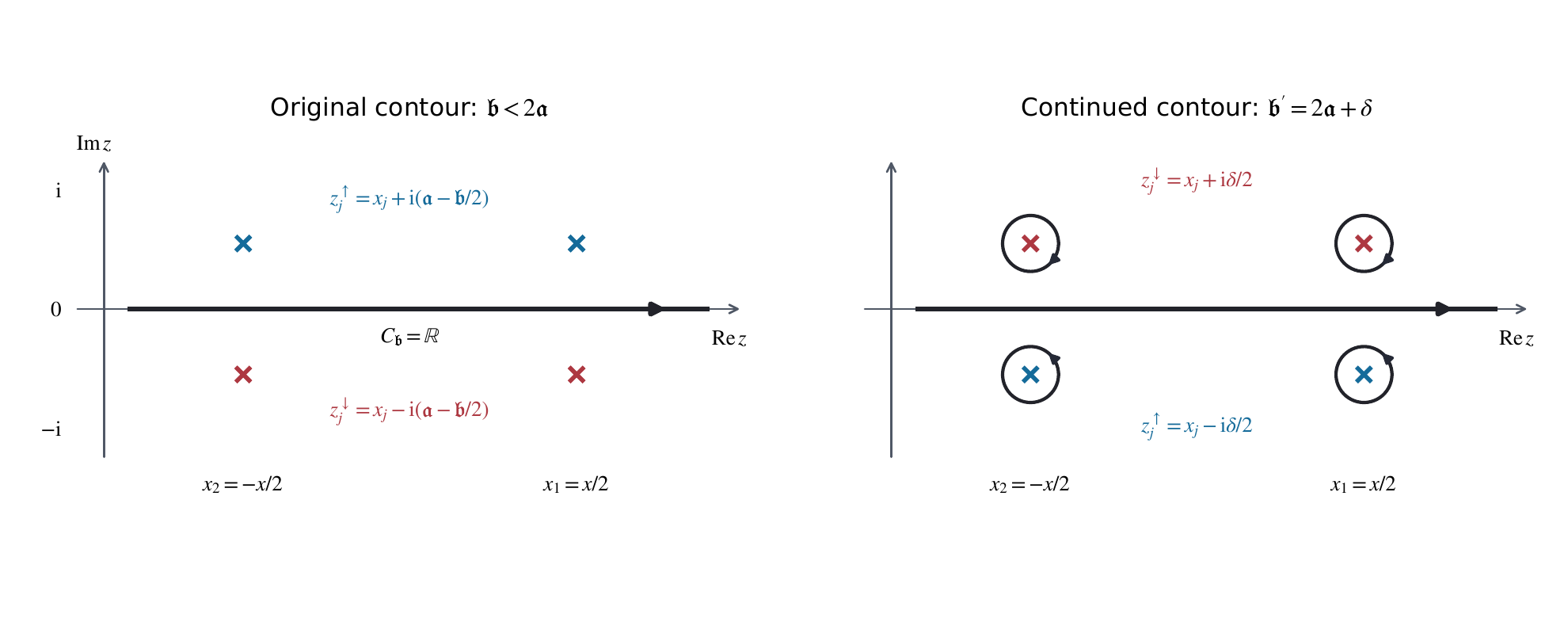}
    \vskip -0.8cm
\caption{Continuation of the integration contour in \eqref{int_rep_wave_function}. For
\(\b<2{\a}\) (left), the real axis separates the poles arising from the
numerator (blue) and from zeros of the denominator (red). On the
Toda lift, \(\b'=\b+\a_-=2\a+\delta\), the nearest poles exchange sides.
The circles in the right panel represent the continued integration
cycle: they are traversed counterclockwise around the blue poles
and clockwise around the red poles. Here \(x_1=x/2\) and
\(x_2=-x/2\).}
  \label{fig:deformation_contour}
\end{figure}

To organize the asymptotic calculation, we introduce the Fourier
scale \(\varpi\), the decay rate 
\(\omega\), the single-factor kernel
\(f_{\b'}\), and its residue \(r_{\b'}\) at \(y=\mathrm{i}\delta/2\):
\begin{equation}
  \varpi=\frac{2\pi}{\a_+\a_-},\qquad
  \omega=\frac{\varpi \b'}{2},\qquad
  f_{\b'}(y)=
    \frac{G(y-\mathrm{i}\b'/2)}{G(y+\mathrm{i}\b'/2)},\qquad
  r_{\b'}=
    \frac{\operatorname*{Res}_{y=-\mathrm{i}\a}G(y)}
         {G(\mathrm{i}(\a+\delta))}.
\end{equation}
The reflection property of \(G\) implies \(f_{\b'}(-y)=f_{\b'}(y)\);
hence
\begin{equation}
  I_{\b'}(z;x,k)
  =e^{2\mathrm{i}kz}f_{\b'}(z-x_1)f_{\b'}(z-x_2).
\end{equation}
The residues of \(f_{\b'}\) at \(y=\mathrm{i}\delta/2\) and
\(y=-\mathrm{i}\delta/2\) are \(r_{\b'}\) and \(-r_{\b'}\),
respectively. Thus, for \(l\neq j\), the four residues in \eqref{eq:continued-contour-residues} are
\begin{equation}
\begin{aligned}
 \operatorname*{Res}_{z=z_j^\uparrow}I_{\b'}(z;x,k)
 &=-r_{\b'}e^{2\mathrm{i}kx_j+k\delta}
       f_{\b'}(x_j-x_l-\mathrm{i}\delta/2),\\
 \operatorname*{Res}_{z=z_j^\downarrow}I_{\b'}(z;x,k)
 &=r_{\b'}e^{2\mathrm{i}kx_j-k\delta}
       f_{\b'}(x_j-x_l+\mathrm{i}\delta/2).
\end{aligned}
\end{equation}

To evaluate the real-axis integral, introduce
\begin{equation}
  \widehat f_{\b'}(s)
  =\int_{\mathbb R}e^{\mathrm{i}sy}f_{\b'}(y)\,dy.
  \label{Fourier_int}
\end{equation}
The hyperbolic-gamma Fourier-transform identity
first gives the corresponding transform 
\eqref{Fourier_int} at an unshifted coupling \(0<\b<2\a\). As the coupling is continued to
\(\b'=2\a+\delta\), the two poles nearest the real \(y\)-axis exchange
sides. Denote by \(\mathcal F_{\b'}(s)\) the continuation of the
hyperbolic-gamma expression, with the integration contour deformed
to keep these poles on their original sides. At \(\b'\), the integral
along the real axis differs from this continued expression by the
pole residues. Since their positions are \(y=\pm\mathrm{i}\delta/2\)
and their residues are \(r_{\b'}\) and \(-r_{\b'}\), respectively, the
difference is
\begin{equation}
 \widehat f_{\b'}(s)-\mathcal F_{\b'}(s)
 =2\pi\mathrm{i}r_{\b'}
   \left(e^{-s\delta/2}+e^{s\delta/2}\right),
\end{equation}
where \(\widehat f_{\b'}\) is the transform along the
real axis.
Thus, we obtain
\begin{eqnarray}
\begin{aligned}
 \widehat f_{\b'}(s)
 &=\mathcal F_{\b'}(s)
   +4\pi\mathrm{i}r_{\b'}
       \cosh\!\left(\frac{\delta s}{2}\right),\\
 \mathcal F_{\b'}(s)
 &=\sqrt{\frac{2\pi}{\varpi}}\,
   G\bigl(-\mathrm{i}(\a+\delta)\bigr)  G\bigl(s/\varpi+\mathrm{i}\delta/2\bigr)
   G\bigl(-s/\varpi+\mathrm{i}\delta/2\bigr).
   \end{aligned}
\end{eqnarray}
Since \(f_{\b'}(y)\sim e^{-\omega|y|}\), Fourier inversion
rewrites the real-axis integral as the convolution
\begin{equation}
 \int_{\mathbb R}I_{\b'}(z;x,k)\,dz
 =\frac{1}{2\pi}\int_{\mathbb R}ds\,
   \widehat f_{\b'}(s)\widehat f_{\b'}(2k-s)
   e^{\mathrm{i}(s-k)x}.
\end{equation}
For \(x>0\), shifting the \(s\)-contour upward encounters the
leading poles at \(s=\mathrm{i}\omega\) and
\(s=2k+\mathrm{i}\omega\). Their residues give, for fixed
real \(k\neq0\),
\begin{equation}
 \int_{\mathbb R} I_{\b'}(z;x,k)\,dz
 =e^{-\omega x}
  \left[
   \widehat f_{\b'}(2k-\mathrm{i}\omega)e^{-\mathrm{i}kx}
   +\widehat f_{\b'}(2k+\mathrm{i}\omega)e^{\mathrm{i}kx}
  \right]+ o(e^{-\omega x}).
\end{equation}
The values of \(\widehat f_{\b'}\) in this formula are understood by
meromorphic continuation in the Fourier argument. Using the
residues displayed above and the same asymptotics of \(f_{\b'}\),
we obtain
\begin{eqnarray}
\begin{aligned}
 &2\pi\mathrm{i}\sum_{j=1}^{2}
 \left(
  \operatorname*{Res}_{z=z_j^\uparrow}I_{\b'}
  -\operatorname*{Res}_{z=z_j^\downarrow}I_{\b'}
 \right)\\
 &\quad=-4\pi\mathrm{i}r_{\b'}e^{-\omega x}
 \left[
  \cosh\!\left(k\delta-\frac{\mathrm{i}\omega\delta}{2}\right)
       e^{-\mathrm{i}kx}
+\cosh\!\left(k\delta+\frac{\mathrm{i}\omega\delta}{2}\right)
       e^{\mathrm{i}kx}
 \right]+o(e^{-\omega x}).
\end{aligned}
\end{eqnarray}
The residue terms therefore cancel the additional terms in
\(\widehat f_{\b'}\), separately for the incoming and outgoing waves.
The continued contour integral has the asymptotics
\begin{equation}
 \int_{C_{\b'}} I_{\b'}(z;x,k)\,dz
 =e^{-\omega x}
  \left[
   \mathcal F_{\b'}(2k-\mathrm{i}\omega)e^{-\mathrm{i}kx}
  +\mathcal F_{\b'}(2k+\mathrm{i}\omega)e^{\mathrm{i}kx}
  \right]+o(e^{-\omega x}).
\end{equation}
As \(w_{\b'}(x)^{1/2}\sim e^{\omega x}\), the two coefficients in
square brackets are the incoming and outgoing coefficients of the
continued wave function, up to their common normalization.

Introduce
\begin{equation}
  c_{\d}(\theta)=\frac{G(\theta+\mathrm{i}\a-\mathrm{i}\d)}
    {G(\theta+\mathrm{i}\a)},\qquad \d=2\a-\b.
\end{equation}
Since \(2\a-\b'=-\delta\), the reflection identity
\(G(-z)=G(z)^{-1}\) gives
\begin{eqnarray}
\begin{aligned}
 S_{\b'}(\theta)
 &=\frac{\mathcal F_{\b'}(2k+\mathrm{i}\omega)}
         {\mathcal F_{\b'}(2k-\mathrm{i}\omega)}
  =\frac{c_{-\delta}(\theta)}{c_{-\delta}(-\theta)}.
\end{aligned}
\end{eqnarray}
For the original coupling, the corresponding coefficient ratio is
\(S_{\b}(\theta)=c_{\d}(\theta)/c_{\d}(-\theta)\), with \(\d=\a_--\delta\). Applying the
hyperbolic-gamma difference equations
\eqref{hyper_diff_eqs} to these two ratios yields
\begin{eqnarray}
 \frac{S_{\b'}(\theta)}{S_{\b}(\theta)}=
\frac{c_{\d-\a_-}(\theta)/c_{\d}(\theta)}{c_{\d-\a_-}(-\theta)/c_{\d}(-\theta)}
 =-\frac{\sinh(\pi(\theta+\mathrm{i}\b))}
         {\sinh(\pi(\theta-\mathrm{i}\b))}
 =\frac{t-u}{tu-1}
 =\rho(u),
\end{eqnarray}
with \(t=e^{-2\pi\I\b}\) and \(\ u=e^{2\pi \theta} \).
Thus the change of scattering phase in \eqref{Sqt_versus_St} follows directly
from the asymptotics of the continued integral representation,
including its pole residues, and yields exactly the relative phase appearing in
the \(t\)-antisymmetric eigenvalue of \(\check R(u)\).

The contour continuation and phase identity above establish the
antisymmetric scattering amplitude for the original Hamiltonian.
It remains to check that the continued wavefunction is also an
eigenfunction of the \emph{same} modular-dual Hamiltonian as the
symmetric-channel wavefunction. On the chosen logarithmic lifts
\eqref{log_parameters}, the coupling shift used above is
\begin{equation}
  \gamma\longmapsto\gamma+\hbar,
  \qquad \b\longmapsto \b+\a_- .
\end{equation}
By continuation of the joint eigenvalue equations,
\(\varPhi_{\b+\a_-}\) diagonalizes \(H_{qt,q}\) and the dual
Hamiltonian constructed at coupling \(\b+\a_-\). The latter coincides
with the dual Hamiltonian constructed at \(\b\). Indeed, its
coefficients are built from
\begin{equation}
  \left[
    \frac{\sinh(\pi (x\pm \I \b)/\hbar)}
         {\sinh(\pi x/\hbar)}
  \right]^{1/2}.
\end{equation}
Under \(\b\mapsto \b+\hbar\), their two square-root factors acquire
opposite constant phases, which cancel in each term of the physical
difference operator.  With the branches fixed by its asymptotic
eigenvalue, this gives
\begin{equation}
  \moddual{\hspace{-0.8mm}H}(\b+\a_-)
   =\moddual{\hspace{-0.8mm}H}(\b).
\end{equation}
Thus \(\varPhi_{\b}\) and \(\varPhi_{\b+\a_-}\) have the same dual eigenvalue
\(2\cosh(k)\), although they diagonalize original scalar
Hamiltonians with different couplings.

Put \(\varkappa(x)=\rho(e^{2\pi x})^{1/2}\), where $\rho(Z)$ is defined in \eqref{eq:rhoZ}. Choose the branch used in the
antisymmetric physical-state condition, and set
\(\varkappa_\infty=\lim_{x\to+\infty}\varkappa(x)\).  For any constant two-particle
spin vector \(v\), define
\begin{equation}
  \varPsi_v(x;k)=
       \varPhi_{\b}(x;k)\Pi^+v
       +\frac{\varkappa(x)}{\varkappa_\infty}\,
          \varPhi_{\b+\a_-}(x;k)\Pi^-v .
\end{equation}
The two channel reductions established above give
\begin{equation}
  H^{\mathrm{spin}}_{t,q}\varPsi_v
       =2\cosh(\hbar k)\varPsi_v .
\end{equation}
Moreover, \(\varkappa(x)\) is invariant under the dual shifts
\(x\mapsto x\pm\I\) on the chosen analytic branch.  It therefore
commutes with the dual Hamiltonian, and
\begin{equation}
 \moddual{\hspace{-0.8mm}H}_{\t,\q}\varPsi_v
       =2\cosh(k)\varPsi_v .
\end{equation}
Evenness of the two scalar functions, together with
\(\varkappa(-x)=\varkappa(x)^{-1}\), also shows that \(\varPsi_v\) obeys the braided
physical-state condition \eqref{braid_exchange}.

Finally, the factor \(\varkappa(x)/\varkappa_\infty\) tends to one in the
fixed-ordering region \(x\to+\infty\).  The incoming coefficient of
\(\varPsi_v\) is therefore \(v\), whereas its outgoing coefficient is
\begin{equation}
 \left(S^0_{t,q}(u)\Pi^+
             +S^0_{qt,q}(u)\Pi^-\right)v
   =S^0_{t,q}(u)
      \left(\Pi^++\frac{t-u}{tu-1}\Pi^-\right)v .
\end{equation}
We have thus constructed physical joint scattering eigenfunctions
for which both commuting Hamiltonians have the scattering matrix
\(S(u)\) of \eqref{Sfull}.  Their dispersion relations differ, but their
incoming and outgoing spin amplitudes are read from the same
wavefunctions.  This conclusion concerns this joint physical
scattering space: the spin-independent dual Hamiltonian, considered
without the original Hamiltonian and exchange condition, does not
select a matrix scattering factor.

% Bibliography

%% [A] Recommended: using JHEP.bst file
\bibliographystyle{JHEP}
\bibliography{biblio-zotero}

%% or
%% [B] Manual formatting (see below)
%% (i) We suggest to always provide author, title and journal data or doi:
%% in short all the informations that clearly identify a document.
%% (ii) please avoid comments such as "For a review'', "For some examples",
%% "and references therein" or move them in the text. In general, please leave only references in the bibliography and move all
%% accessory text in footnotes.
%% (iii) Also, please have only one work for each \bibitem.
\end{document}